%% file: 2026_rade_v2.tex
\documentclass[journal]{IEEEtran}
\usepackage{amsmath}
\usepackage{hyperref}
\usepackage{graphicx}
\usepackage{tikz}
\usetikzlibrary{calc,arrows,shapes,positioning,automata}
\usepackage{tkz-euclide}
\usepackage[numbib]{tocbibind}
\usepackage{float}
\usepackage{array}
\usepackage{bm}
\usepackage{siunitx}  
\usepackage{algorithm}
\usepackage[noend]{algpseudocode}
\usepackage{amssymb}
\usepackage{booktabs,multirow}
 
\makeatletter
\def\BState{\State\hskip-\ALG@thistlm}
\makeatother

\begin{document}


\tikzset{
block/.style = {draw, fill=white, rectangle, minimum height=3em, minimum width=3em},
tmp/.style  = {coordinate}, 
circ/.style= {draw, fill=white, circle, node distance=1cm, minimum size=0.6cm},
input/.style = {coordinate},
output/.style= {coordinate},
pinstyle/.style = {pin edge={to-,thin,black}},
snake it/.style={decorate, decoration=snake}
}

\title{A Narrowband, Low-Delay Radio Autoencoder for Speech over HF Radio with Emergent Pilots}

\author{
\IEEEauthorblockN{David Rowe\IEEEauthorrefmark{1}} \\
\IEEEauthorblockA{\IEEEauthorrefmark{1}Supported by a grant from Amateur Radio Digital Communications.} 
}

\maketitle

\begin{abstract}

Recent work in the field of HF speech communication has shown an autoencoder can replace many of the traditional signal processing elements with a neural network, resulting in high quality, robust speech that surpasses existing analog and digital radio systems over a range of signal to noise ratios (SNRs).
The encoder takes a vocoder feature set (short term spectrum, pitch, voicing), and produces discrete time, but continuously valued quadrature amplitude modulation (QAM) symbols. 
We use orthogonal frequency division multiplexing (OFDM) to send and receive these symbols over high frequency (HF) radio channels. 
The decoder converts received QAM symbols to vocoder features suitable for synthesis. 
In this paper we present RADE V2, which extends this work by showing the classical digital signal processing (DSP) functions such as channel equalisation, frame synchronisation, and fine timing and frequency offset compensation can also be absorbed into the neural codec.
No synchronisation symbols are inserted at design time, however analysis of the trained waveform shows evidence of emergent pilot-like symbols and their use as a phase reference.
A new training method minimises the peak to average power ratio (PAPR) to just 3.5 dB, and the waveform has a spectrally pure signal in a remarkably narrow bandwidth of 820 Hz.
The frame size is just 40 ms, giving low algorithmic delay.
Over simulated and real world HF radio channels we have achieved output speech intelligibility that surpasses existing analog radio systems by 10 dB, and improves on our original neural codec (RADE V1) by 3 dB.
\end{abstract}

\section{Introduction}

This paper describes a radio autoencoder \cite{oshea2017introductiondeeplearningphysical} derived from RADE V1 \cite{rowe2025autoencoder} to send speech over HF radio channels.
We denote the family of such systems RADE (RADio autoEncoder).

Our contribution is a radio autoencoder for sending speech over HF radio channels with the following innovations:
\begin{enumerate}
\item At low signal to noise ratios (SNRs), a 3~\si{dB} improvement over RADE V1 on additive white Gaussian noise (AWGN) and multipath channels.
\item No pilot or unique word symbols are inserted at design time. Fine frequency and timing offsets, HF channel phase distortion and frame synchronisation are handled by neural networks.
\item Analysis showing evidence of emergent pilot information in the trained waveform, a phase reference concentrated on a few symbols of each frame, of the auxiliary data symbol being encoded by a learned frequency domain spreading code, and of weak edge carriers that control the PAPR like reserved tones (Sections~\ref{sec:structure} and \ref{sec:papr_analysis}).
\item A peak to average power ratio (PAPR) of just 3.5~\si{dB}, exceptional for OFDM and significantly better than compressed analog single sideband (SSB) (6--8~\si{dB}).
\item A 99\% power occupied bandwidth (OBW) of just 820 \si{Hz}, one third of analog SSB.
\item Exceptionally short 40 \si{ms} frames enabling low latency and natural fast turn around push to talk (PTT) speech.
Comparable classical DSP systems often employ interleavers of several seconds to cope with the HF channel.
\item Minimal classical digital signal processing (DSP) - only coarse frequency estimation, symbol timing and some acquisition functions which are elegantly handled by well known properties of the OFDM symbols.
\end{enumerate}

The intuition for this work is as follows.
RADE V1 showed us it was possible to use a neural network to send high quality speech over HF radio, replacing classical DSP functions such as forward error correction, quantisation, and interleaving with a neural network and end-end training.
RADE V1 used classical DSP and pilot symbols to estimate and correct the phase offset of received QAM symbols.
This incurred losses of around $3~\si{dB}$ from the overhead of inserted pilot symbols and deviation of estimator performance from ideal at low SNRs.
The DSP equaliser (EQ) has knowledge of just one modem frame, but HF channels often evolve slowly over time.
Machine learning (ML) systems have the ability to perform the maths (e.g. complex numbers, rotations, trig functions, least-squares estimation) required for phase estimation.
We reason the network will also extract channel information from the payload symbols, be able to include time-based dependencies currently ignored by the DSP, and jointly optimise the equalisation with the other signal processing functions, resulting in superior overall performance to classical DSP equalisation.
RADE V1 works well at negative $E_s/N_0$, an unusual operating point for discrete time communications systems (equivalent to $BER>0.2$ in a digital phase shift keying (PSK) system).
In this region AWGN dominates and other channel impairments such as phase, frequency, and intersymbol interference (ISI) have a small impact on performance.
This supports novel system design choices for RADE V2.

In Section \ref{sec:design} we describe the design of the RADE V2 system, including an overview of the classical DSP and ML components.
In Section \ref{sec:training} we describe how the RADE encoder and decoder are trained to handle the HF channel impairments without explicit insertion of pilot symbols.
Section \ref{sec:classical_dsp} describes the classical DSP components in more detail.
In Section \ref{sec:frame_sync} the frame synchronisation system and training is presented.
Results are presented Section \ref{sec:evaluation}, and we provide concluding remarks and suggestions for further work in with Section \ref{sec:conclusion}.

\section{RADE V2 Design}
\label{sec:design}

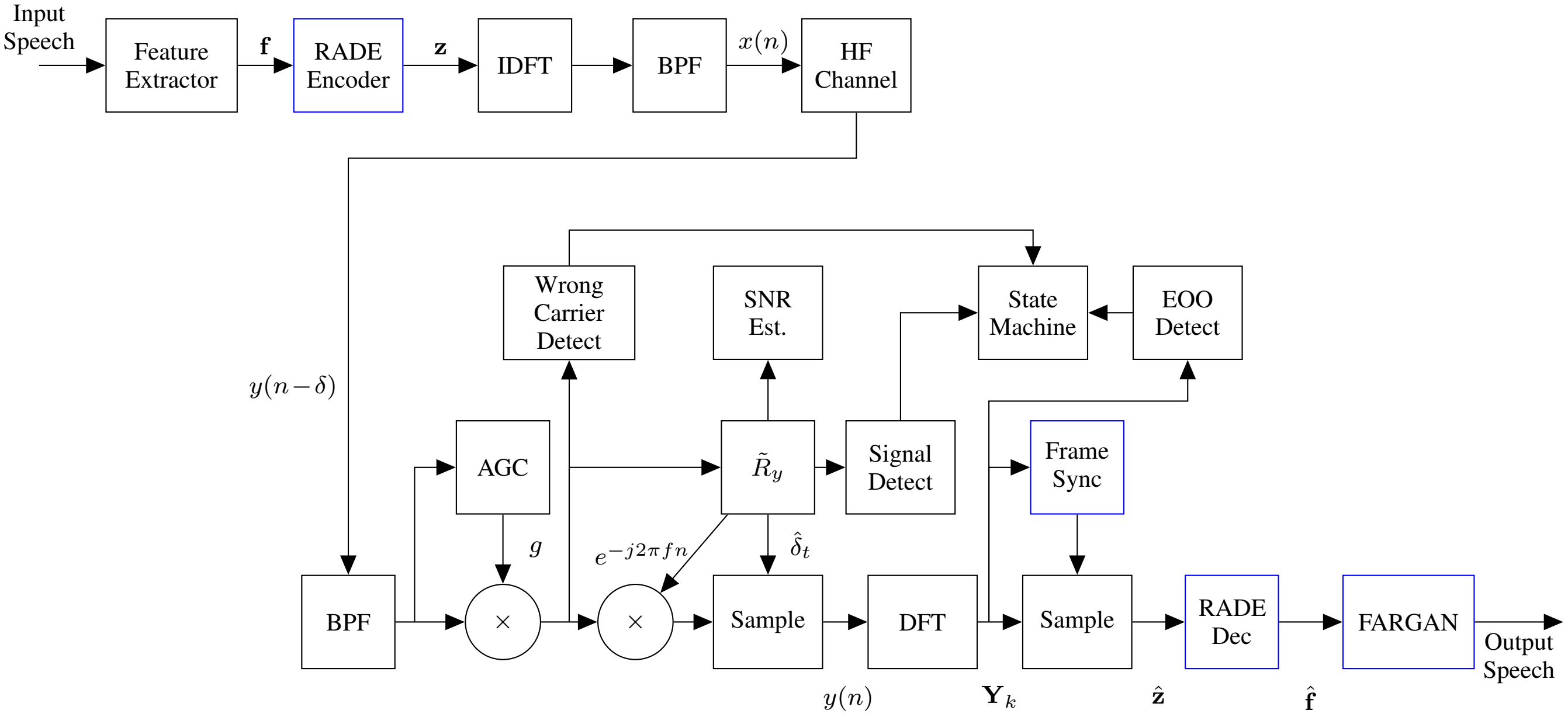
\begin{figure*} [h]
\begin{center}
\begin{tikzpicture}[auto, node distance=1.5cm,>=triangle 45,x=1.0cm,y=1.0cm,align=center,text width=0.75cm,font=\footnotesize]

\node [input] (sinput) at (0,2.8) {};
\node [block, text width=1.25cm] (feat_ex) at (1.5,2.8) {Feature Extractor};
\node [block, draw=blue, text width=1cm] (rade_enc) at (3.5,2.8) {RADE Encoder};
\node [block] (idft) at (5.5,2.8) {IDFT};
\node [block] (txbpf) at (7.25,2.8) {BPF};
\node [block, text width=1cm] (hf) at (9.25,2.8) {HF Channel};

\node [block] (bpf) at (3.5,-3.5) {BPF};
\node [tmp] (z) at (4.25,-3.5) {};
\node [circ, text width=0.5cm] (agc_mult) at (5.25,-3.5) {$\times$};
\node [block] (agc) at (5.25,-1.75) {AGC};
\node [tmp] (z1) at (6.0,-3.5) {};
\node [circ, text width=0.5cm] (freq_mult) at (6.75,-3.5) {$\times$};
\node [block, text width=1cm] (sample1) at (8.25,-3.5) {Sample};
\node [block] (autoc) at (8.25,-1.75) {$\tilde{R}_y$};
\node [block, text width=1cm] (sig_det) at (9.75,-1.75) {Signal Detect};
\node [block, text width=1cm] (dft) at (10.0,-3.5) {DFT};
\node [tmp] (z2) at (10.75,-3.5) {};
\node [block, text width=1cm] (sample2) at (11.75,-3.5) {Sample};
\node [block, draw=blue] (fsync) at (11.75,-1.75) {Frame Sync};
\node [block, draw=blue] (rade_dec) at (13.5,-3.5) {RADE Dec};
\node [block, draw=blue, text width=1.25cm] (fargan) at (15.5,-3.5) {FARGAN};
\node [output] (soutput) at (17.25,-3.5) {};

\node [block, text width=1.25cm] (wrong_k) at (6.0,0) {Wrong Carrier Detect};
\node [block, text width=1cm] (snr) at (8.25,0) {SNR Est.};
\node [block, text width=1cm] (state_mach) at (11.25,0) {State Machine};
\node [block, text width=1cm] (eoo) at (13.0,0) {EOO Detect};

\draw [->] (sinput) node[above, text width=1cm] {Input Speech} -- (feat_ex);
\draw [->] (feat_ex) -- node[above,text width=1cm] {$\bf{f}$} (rade_enc);
\draw [->] (rade_enc)-- node[above] {$\mathbf{z}$}(idft);
\draw [->] (idft) -- (txbpf);
\draw [->] (txbpf) -- node[above] {$x(n)$} (hf);

\draw [->] (hf.south) |- (3.5,1.75) -- node[left, text width=1cm, pos=0.55] {$y(n-\delta)$} (bpf);
\draw [->] (bpf) -- (agc_mult);
\draw [->] (agc_mult) -- (freq_mult);
\draw [->] (z) |- (agc);
\draw [->] (agc) -- node[right, text width=0.5cm] {$g$} (agc_mult);
\draw [->] (z1) |- (autoc);
\draw [->] (z1) -- (wrong_k.south);
\draw [->] (freq_mult) -- (sample1);
\draw [->] (autoc) -- (sig_det);
\draw [->] (autoc.north) -- (snr.south);
\draw [->] (sig_det.north) |- (state_mach.west);
\draw [->] (wrong_k.north) -- ++(0,0.4) -| (state_mach.north);
\draw [->] (eoo) -- (state_mach);
\draw [->] (autoc) -- node[above, left=0.5cm, text width=0.5cm] {$e^{-j2 \pi f n}$} (freq_mult);
\draw [->] (autoc) -- node[right, text width=0.5cm] {$\hat{\delta}_t$} (sample1);
\draw [->] (sample1) -- node[below=0.6cm, text width=0.5cm] {$y(n)$} (dft);
\draw [->] (dft) -- node[below=0.6cm, text width=0.5cm] {$\mathbf{Y}_k$} (sample2);
\draw [->] (fsync) -- (sample2);
\draw [->] (z2) |- (fsync);
\draw [->] (z2) |- (10.75,-1.0) -| (eoo.south);
\draw [->] (sample2) -- node[below=0.6cm, text width=0.5cm] {$\hat{\mathbf{z}}$} (rade_dec);
\draw [->] (rade_dec) -- node[below=0.6cm, text width=0.5cm] {$\hat{\mathbf{f}}$} (fargan);
\draw [->] (fargan) -- node[below, text width=1cm] {Output Speech} (soutput);

\end{tikzpicture}
\end{center}
\caption{RADE V2 System.
The ML components are in blue, classical DSP in black.
BPF denotes band pass filter, AGC automatic gain control, SNR signal to noise ratio, and EOO end of over.
The smoothed autocorrelation of the cyclic prefix $\tilde{R}_y$ from Eq. (\ref{eq:timing_kernelb}) is used for timing and frequency offset estimation, signal detection, and SNR estimation.
The wrong carrier (Section~\ref{sec:wrong_k}) and EOO (Section~\ref{sec:state_machine}) detectors are inputs to the state machine.
OFDM and quadrature reshaping, the auxiliary data element, cyclic prefix insertion and removal operations are not illustrated. }
\label{fig:rade_v2_system}
\end{figure*}

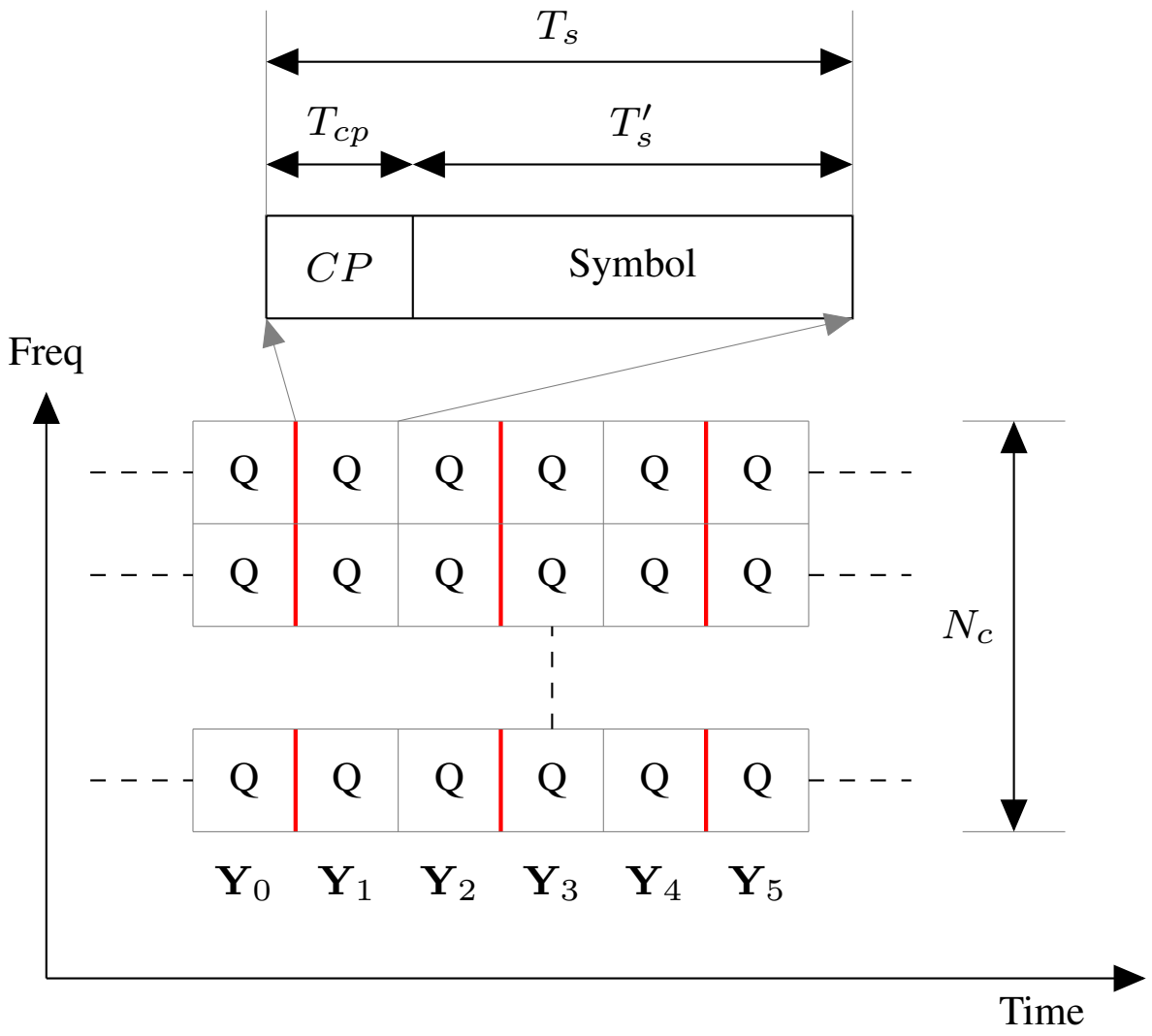
\begin{figure} [h]
\begin{center}
\begin{tikzpicture}[>=triangle 45,x=1.0cm,y=1.0cm,font=\footnotesize]
\draw[->] (-0.5,-1) -- (7,-1) node [below, align=left, text width=2cm]{Time};
\draw[->] (-0.5,-1) -- (-0.5,3) node [above]{Freq};

\def\step{0.7}
\def\xlines{6}

\def\xmin{0.5}

\def\xminA{1.5}
\def\xmaxA{4.5}
\def\ymin{2}
\def\ymax{4}
\def\ymaxA{3}

\foreach \i in {0,2,4,6} {
	\draw [very thin,gray] (\xmin+\i*\step,2*\step) -- (\xmin+\i*\step,4*\step);
}
\foreach \i in {1,3,5} {
	\draw [thick,red] (\xmin+\i*\step,2*\step) -- (\xmin+\i*\step,4*\step);
}

\foreach \i in {2,...,4} {
	\draw [very thin,gray] (\xmin,\i*\step) -- (\xmin+\xlines*\step,\i*\step);
}

\foreach \i in {2,...,3} {
	\foreach \j in {0,1,2,3,4,5} {
		\draw (\xmin+\j*\step+0.5*\step,\i*\step+0.5*\step) node {Q};
	}
}

\foreach \i in {0,2,4,6} {
	\draw [very thin,gray] (\xmin+\i*\step,0) -- (\xmin+\i*\step,\step);
}
\foreach \i in {1,3,5} {
	\draw [thick, red] (\xmin+\i*\step,0) -- (\xmin+\i*\step,\step);
}

\foreach \i in {0,...,1} {
	\draw [very thin,gray] (\xmin,\i*\step) -- (\xmin+\xlines*\step,\i*\step);
}

\foreach \j in {0,1,2,3,4,5} {
	\draw (\xmin+\j*\step+0.5*\step,0.5*\step) node {Q};
}

\draw [dashed] (\xmin+3.5*\step,1*\step) -- (\xmin+3.5*\step,2*\step);
\foreach \i in {0,2,3} {
    \draw [dashed] (\xmin-\step,\i*\step+0.5*\step) -- (\xmin,\i*\step+0.5*\step);
    \draw [dashed] (\xmin+\xlines*\step,\i*\step+0.5*\step) -- (\xmin+\xlines*\step+\step,\i*\step+0.5*\step);
}

\foreach \j in {0,1,2,3,4,5} {
	\node at (\xmin+\j*\step+0.5*\step,-0.5*\step) {$\mathbf{Y}_{\j}$};
}

\def\ncx{7.5}
\draw [very thin,gray] (\xmin+\ncx*\step,4*\step) -- (\xmin+\ncx*\step+\step,4*\step);
\draw [very thin,gray] (\xmin+\ncx*\step,0) -- (\xmin+\ncx*\step+\step,0);
\draw [<->] (\xmin+\ncx*\step+0.5*\step,0) --  node[left] {$N_c$} (\xmin+\ncx*\step+0.5*\step,4*\step);


\def\xa{1}
\def\ya{3.5}
\def\xb{5}

\draw (\xa,\ya) -- (\xb,\ya) -- (\xb,\ya+\step) -- (\xa,\ya+\step) -- (\xa,\ya);
\draw (2,\ya) -- (2,\ya+\step);
\draw [very thin,gray,->] (\xmin+\step,4*\step) -- (\xa,\ya);
\draw [very thin,gray,->] (\xmin+2*\step,4*\step) -- (\xb,\ya);
\node[align=center] at (1.5,\ya+0.5*\step) {$CP$};
\node[align=center] at (3.5,\ya+0.5*\step) {Symbol};
\draw [<->] (\xa,\ya+1.5*\step) -- node[above] {$T_{cp}$} (\xa+1,\ya+1.5*\step);
\draw [<->] (\xa+1,\ya+1.5*\step) -- node[above] {$T^\prime_s$} (\xb,\ya+1.5*\step);
\draw [<->] (\xa,\ya+2.5*\step) -- node[above] {$T_s$} (\xb,\ya+2.5*\step); 
\draw [very thin,gray] (\xa,\ya+\step) -- (\xa,\ya+3*\step);
\draw [very thin,gray] (\xb,\ya+\step) -- (\xb,\ya+3*\step);
\end{tikzpicture}
\end{center}
\caption{RADE V2 OFDM frame, a time-frequency canvas of QAM symbols $Q$, none of which are allocated as pilot or unique word symbols at design time; training decides how each is used (Section~\ref{sec:structure}). 
Each symbol is comprised of a $T_{cp}=0.004$ second cyclic prefix (CP) and a $T_s^\prime=0.016$ second symbol.
The DFT of the $k$-th time domain symbol is a length $N_c$ vector (column in this figure) of frequency domain symbols denoted $\mathbf{Y}_k$.
Each frame (delineated by red vertical lines) contains 28 QAM symbols spread over $N_s=2$ OFDM symbols in time by $N_c=14$ carriers in frequency. 
This is an example of ``odd" frame sync, e.g. $\hat{\mathbf{z}}=[\mathbf{Y}_1,\mathbf{Y}_2], [\mathbf{Y}_3,\mathbf{Y}_4],...$.}
\label{fig:ofdm_frame}
\end{figure}

In this section we present the RADE V2 design, illustrated in Fig. \ref{fig:rade_v2_system}.
Key system parameters are presented in Table \ref{tab:v2_params}, and the OFDM frame design in Fig. \ref{fig:ofdm_frame}.
The transmitter takes input speech, and generates a transmit signal $x(n)$ which is transmitted over a HF channel.
The receiver takes the off air signal $y(n-\delta)$ and generates synthesised output speech.
We use 21-dimensional feature vectors $\mathbf{f}$ that consist of 18~Bark-scale cepstral coefficients, the pitch period, a voicing parameter, and an auxiliary data element. 
The 25 bit/s auxiliary data channel is supported by encoding binary phase shift keying (BPSK) symbols on the auxiliary data element, useful for low bit rate text metadata such as callsign and station location information.
The goal of the RADE system is to move vocoder feature vectors $\mathbf{f}$ over the HF channel with minimal distortion.  
As in RADE V1 \cite{rowe2025autoencoder}, we employ the FARGAN vocoder~\cite{valin2024low} for high quality neural speech synthesis.

The RADE V2 encoder and decoder use the same architecture as RADE V1 \cite{rowe2025autoencoder}, despite having absorbed several more classical DSP signal processing functions. Two hyper parameters differ: the latent dimension $d=56$ (V1: 80) and the decoder layer width 128 (V1: 96).
The encoder and decoder are again described here for completeness.
The RADE encoder and decoder form an autoencoder that is trained to minimise the reconstruction loss $\mathcal{L}(\mathbf{f}, \hat{\mathbf{f}})$ between the input features~$\mathbf{f}$ and the decoded features~$\hat{\mathbf{f}}$.
The feature vectors $\mathbf{f}_n$ generated every 10~ms are concatenated and passed to the RADE encoder every 40~ms (frame rate of 25~Hz).
They are transformed to a $d=56$ dimensional vector $\bf{z}$ by a stack of 1D convolutional (conv) and gated recurrent units (GRU), arranged in a DenseNet-like~\cite{huang2017densely} topology.
This encoder was derived from DRED~\cite{valin2024dred}, with the quantisation steps deleted. 
For 40~ms time-step $n=0,4,8,...$, each stage can be represented by:
\begin{equation}
\mathbf{z}_{i+1} = [\mathbf{z}_i,\mathrm{conv_i}([\mathbf{z}_i, \; \mathrm{GRU_i}(\mathbf{z}_i)])], \quad i=1..6
\end{equation}
where $\mathbf{z}_1=\mathrm{dense}([\mathbf{f}_n,...,\mathbf{f}_{n+3}])$, the encoder output $\mathbf{z}=\mathrm{dense}(\mathbf{z}_6)$, and $\mathrm{dense}()$ is a fully connected layer.
The decoder has a similar, but symmetrical design, but includes an additional gated linear unit (GLU) in each stage.
\begin{equation}
\mathbf{y}_{i+1} = [\mathbf{y}_i,\mathrm{conv_i}([\mathbf{y}_i, \; \mathrm{GLU_i}(\mathrm{GRU_i}(\mathbf{y}_i))])], \quad i=1..6
\end{equation}
where $\mathbf{y}_1=\mathrm{dense}(\mathbf{\hat{z}})$ and the output feature vectors $[\mathbf{\hat{f}}_n,...,\mathbf{\hat{f}}_{n+3}]=\mathrm{dense}(\bf{y}_6)$.

In the receiver - symbol timing, automatic gain control (AGC), coarse frequency correction, and discrete Fourier transform (DFT) steps are performed using classical DSP.
A vector of complex QAM symbols in a time-frequency matrix are then passed to the RADE decoder, which is trained to handle fine frequency and timing offsets, and phase and magnitude distortion and AWGN noise of the HF channel.
The RADE encoder and decoder also jointly perform the classical DSP equivalents of quantisation and error protection, and are trained to minimise distortion of the vocoder features $\mathbf{f}$ over a range HF channel SNRs.

This approach represents one choice of DSP/ML partition in the system design.
By placing the ML components before and after the inverse DFT (IDFT) and DFT, we can perform the neural network ``heavy lifting" at the symbol rate for computational efficiency.

\begin{table} [h]
\caption{RADE V2 Parameters. CP denotes cyclic prefix.}
\label{tab:v2_params}
\centering
\begin{tabular}{ l | c | c | l }
 \hline
 Name & Symbol & Value & Note \\
 \hline
 Carriers & $N_c$ & 14 \\
 99\% power occupied bandwidth & OBW & 820 \si{Hz} & 10 \si{Hz} RBW \\
 Peak to Average Power Ratio & PAPR &  3.5 \si{dB} & peak PAPR, Eq. (\ref{eq:peak_papr}) \\
 Symbol Rate & $R_s$ & 50 \si{Hz} \\
 Symbol Period & $T_s^\prime$ & 16 \si{ms} & excluding CP \\
 Symbol Period & $T_s$ & 20 \si{ms} & including CP \\
 Carrier spacing & $F_s/M$ & 62.5 \si{Hz} & $1/T_s^\prime$ \\
 Cyclic Prefix & $T_{cp}$ & 4 \si{ms} \\
 Encoded vector $\mathbf{z}$ dimension & $d$ & 56 \\
 Frame duration (seconds) & $T_z$ & 40 \si{ms} \\
 Frame duration (symbols) & $N_s$ & 2 \\
 Number of symbols per frame & $N_{smf}$ & 28 \\
 Sample Rate & $F_s$ & 8000 \si{Hz} \\
 Symbol length (samples) & $M$ & 128 & excluding CP \\
 Cyclic Prefix length (samples) & $N_{cp}$ & 32  \\
 \hline
\end{tabular}
\end{table}

\section{Training}
\label{sec:training}

In this section we describe the training of the RADE encoder and decoder.
We established the following requirements for this work:
\begin{enumerate}
\item Track phase distortion for the multipath poor (MPP) HF channel as it evolves.
\item Accommodate a $\pm 2$~\si{Hz} frequency offset, which will shift all carriers up or down in frequency. 
\item Use $R_s\approx50$ \si{Hz} to avoid sensitivity of frequency offset to OFDM carrier spacing and handle fast fading.
\item Handle small timing errors due to non-ideal timing estimators, that induce linear phase shift across carriers.
\item Work over a range of SNRs with performance comparable to RADE V1.
\item High SNR loss no worse than RADE V1.
\end{enumerate}

The HF model, training procedure, and dataset is based on \cite{rowe2025autoencoder}, with the 205 hour training dataset reshaped into 4~\si{second} sequences.
The model was trained for 200 epochs with a batch size of 512, using the Adam optimiser \cite{kingma2015adam} with $\beta_1=0.8$ and $\beta_2=0.95$, and a learning rate of $0.003/(1+10^{-4}s)$ at update $s$. The exact training command is given in the \texttt{radae} repository \cite{radae_repo}.
While the same network design as RADE V1 was employed (e.g. encoder and decoder with 6 layers with skip connections), the training model required significant changes.
Unlike RADE V1, the fading channel model $\mathbf{h}$ was applied in complex form, and uniformly distributed random frequency offset $[-2,2]$~Hz and timing offsets $[-1,1]$~ms were introduced to model all sources of phase distortion.
All of these impairments are applied in the frequency domain, and kept constant for each training sequence. In practice the fine timing offset will vary slowly due to small differences in the transmitter and receiver sample clocks. For example, a large clock offset of 100~ppm ($10^{-4}$) at $F_s=8$~kHz is a timing drift of $F_s \times 10^{-4} = 0.8$ samples per second.
Given we train with sequences 4 seconds in length we model the timing offset as constant over each training sequence.

RADE V1 included a non-linearity in the training loop to model the power amplifier (PA) compression.
Given a fixed noise level, this encouraged the network to train a low PAPR OFDM waveform to maximise the root mean square (RMS) power given a fixed peak power level.
A remarkably low PAPR of less than 1~\si{dB} was obtained.
However real world trials indicated this was obtained at the expense of occupied bandwidth.
While the 6~\si{dB} main lobe bandwidth was a reasonable 1500~\si{Hz}, the non-linearity generated wideband intermodulation noise outside of the main lobe.
This noise meant the 99\% power OBW was much wider than the main lobe bandwidth, and effectively defined by the commercial off-the-shelf (COTS) SSB transmitter filter.
Filtering this noise using a typical COTS SSB transmitter bandwidth of 2000~\si{Hz} resulted in a PAPR of $\approx 4.5$~\si{dB}, negating a proportion of the PAPR gains obtained in training.

In RADE V2 we used a different approach for PAPR and OBW control.
We removed the non-linearity, and added a peak power term to the loss function.
A band pass filter was inserted into the training loop to ensure the waveform would pass seamlessly through typical COTS SSB transmitters.
The result was a narrow band waveform with a well defined 99\% power OBW of 820~\si{Hz}, and a PAPR of around 3.5 \si{dB}, roughly a 1~\si{dB} improvement over practical implementations of RADE V1.

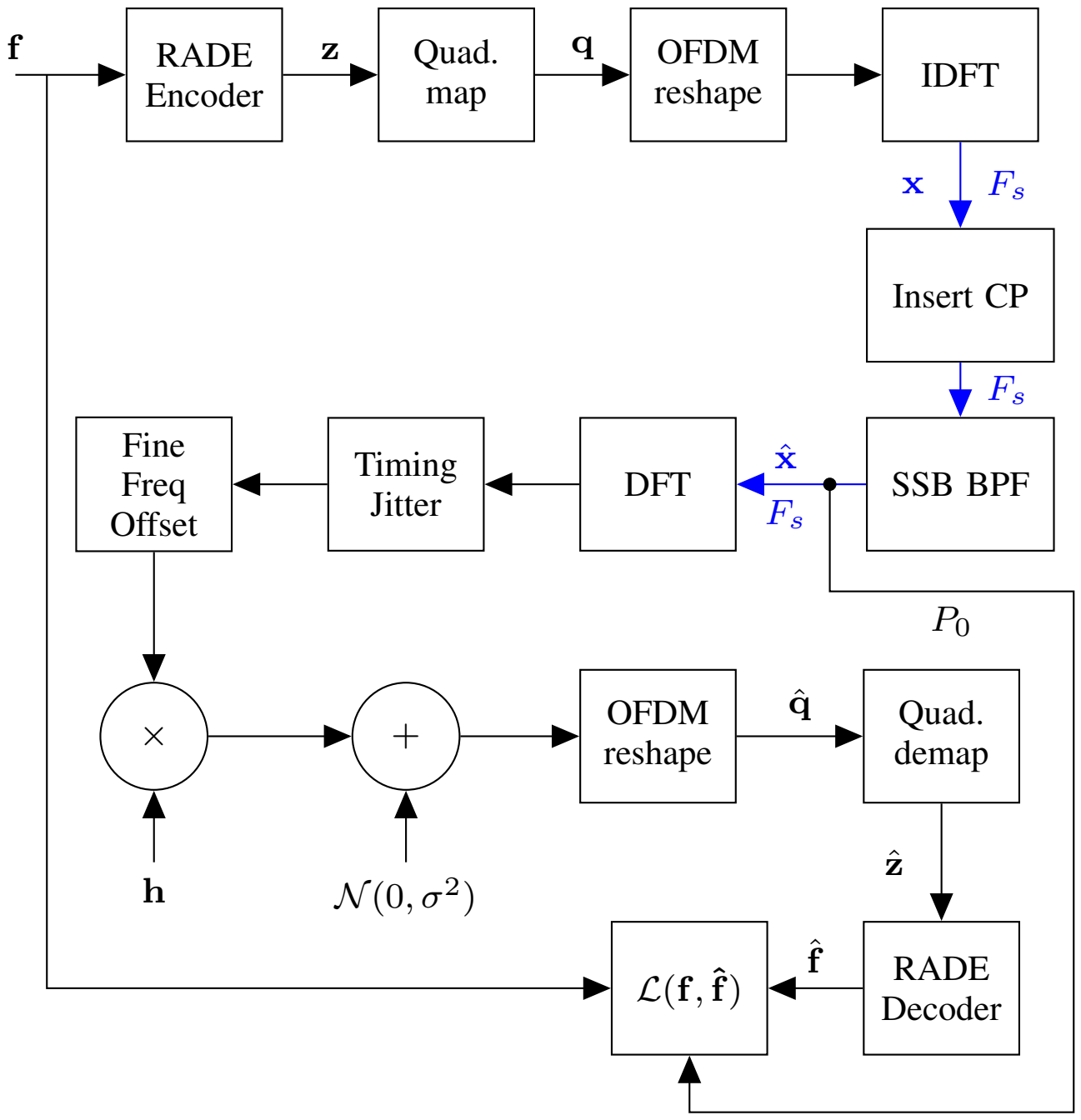
\begin{figure}[h]
\begin{center}
\begin{tikzpicture}[auto, node distance=2cm,>=triangle 45,x=1.0cm,y=1.0cm,align=center,text width=1cm, font=\footnotesize]

\node [input] (rinput) {};
\node [tmp, right of=rinput,node distance=0.25cm] (z) {};
\node [input, right of=rinput,node distance=0.25cm] (junc) {};
\node [block, right of=rinput,node distance=1.5cm] (rade_enc) {RADE Encoder};
\node [block, right of=rade_enc,node distance=2cm] (quad_map) {Quad. map};
\node [block, right of=quad_map,node distance=2cm] (ofdm_frame) {OFDM reshape};
\node [block, right of=ofdm_frame,node distance=2cm] (idft) {IDFT};
\node [block, below of=idft,node distance=1.75cm, text width=1.25cm] (insert_cp) {Insert CP};
\node [block, below of=insert_cp,node distance=1.5cm, text width=1.25cm] (ssb_bpf) {SSB BPF};
\node [block, left of=ssb_bpf,node distance=2.4cm] (dft) {DFT};
\node [block, left of=dft,node distance=2cm] (timing_jitter) {Timing Jitter};
\node [block, left of=timing_jitter,node distance=2cm] (fine_freq) {Fine Freq Offset};

\node [circ, below of=fine_freq,node distance=2cm, text width=0.5cm] (multipath) {$\times$};
\node [input, below of=multipath,node distance=1cm] (H) {};
\node [circ, below of=timing_jitter,node distance=2cm, text width=0.5cm] (awgn) {$+$};
\node [input, below of=awgn,node distance=1cm] (noise) {};

\node [block, right of=awgn,node distance=2cm] (ofdm_deframe) {OFDM reshape};
\node [block, right of=ofdm_deframe,node distance=2.25cm] (quad_demap) {Quad. demap};
\node [block, below of=quad_demap,node distance=2cm] (rade_dec) {RADE Decoder};
\node [block, left of=rade_dec,node distance=2cm] (loss) {$\mathcal{L}(\bf{f},\hat{\bf{f}})$};
\node [tmp, left of=loss,node distance=1cm] (z1) {};

\draw [->] node[above,text width=1cm] {$\bf{f}$} (rinput) -- (rade_enc);
\draw [->] (rade_enc) -- node[above, text width=0.5cm] {$\bf{z}$} (quad_map);
\draw [->] (quad_map) -- node[above, text width=0.5cm] {$\bf{q}$} (ofdm_frame); 
\draw [->] (ofdm_frame)-- (idft); 
\draw [blue,->] (idft) -- node[right, text width=0.5cm] {$F_s$} node[left, text width=0.5cm] {$\bf{x}$} (insert_cp); 
\draw [blue,->] (insert_cp) -- node[right, text width=0.5cm] {$F_s$} (ssb_bpf);
\draw [blue,->] (ssb_bpf) --  node[pos=0.62, below] {$F_s$} node[pos=0.62, above] {$\hat{\bf{x}}$} (dft);
\coordinate (xtap) at ($(dft.east)!0.72!(ssb_bpf.west)$);
\fill (xtap) circle (1.5pt);
\draw [->] (xtap) -- ++(0,-0.85) -- node[below] {$P_0$} ($(ssb_bpf.east)+(0.15,-0.85)$) |- ($(loss.south)+(0,-0.45)$) -- (loss.south);
\draw [->] (dft) -- (timing_jitter); 
\draw [->] (timing_jitter) -- (fine_freq); 
\draw [->] (H) node[below,text width=0.5cm] {$\bf{h}$} -- (multipath); 
\draw [->] (fine_freq)-- (multipath); 
\draw [->] (noise) node[below,text width=1.2cm] {$\mathcal{N}(0,\sigma^2)$} -- (awgn); 
\draw [->] (multipath)-- (awgn); 
\draw [->] (awgn)-- (ofdm_deframe); 
\draw [->] (ofdm_deframe)--  node[above, text width=0.5cm] {$\hat{\bf{q}}$} (quad_demap); 
\draw [->] (quad_demap) -- node[left, text width=0.5cm] {$\hat{\bf{z}}$} (rade_dec); 
\draw [->] (rade_dec) -- node[above, text width=1cm] {$\hat{\bf{f}}$} (loss) ;
\draw [->] (z) |- (z1) -- (loss);

\end{tikzpicture}
\end{center}
\caption{Configuration used for encoder/decoder training of RADE V2.
A mixed sample rate model is used for joint PAPR minimisation and optimisation for multipath channels.
The rate $F_s$ signals are blue, all other signals are rate $R_s$.
The channel model vector $\bf{h}$ applied to the OFDM QAM symbols is complex.
The SSB band pass filter (BPF) is applied at rate $F_s$, and the peak power $P_0$ of the filtered transmit signal is used in the loss function (\ref{eq:loss}).
}
\label{fig:rade_training}
\end{figure}

The loss function is based on the work in \cite{valin2024dred}, with terms added for the BPSK data symbol and peak level (PAPR) management:
\begin{equation}
\label{eq:loss}
\mathcal{L}(\mathbf{f}, \hat{\mathbf{f}}) = D(\mathbf{f}, \hat{\mathbf{f}}) + (1 - P_0)^2
\end{equation}
where $P_0 = \max |x(n)|^2$ is the peak power of the transmit signal, the maximum over all samples in the training sequence, and the distortion term is:
\begin{align}
D(\mathbf{f}, \hat{\mathbf{f}}) = \Bigl\langle
&w_{ceps}\|\hat{\mathbf{c}} - \mathbf{c}\|^2 + w_{pitch}\, w_v\, |\hat{p} - p| \nonumber \\
&+ w_{corr}(\hat{v} - v)^2 + w_{data}(\hat{b} - b)^2
\Bigr\rangle_t
\end{align}
where $\mathbf{c}$, $p$, $v$, $b$ are the cepstral vector, pitch, voicing correlation,
and auxiliary BPSK data symbol respectively (each with an empirically adjusted weight), $\langle \cdot \rangle_t$ denotes the mean over each training sequence, and $w_v = [\mathrm{relu}(v + 0.5)]^2$ weights the pitch term
by voicing strength.
The auxiliary data symbol $b$ supports a 25~bit/s side channel by encoding a BPSK symbol on one element of the feature vector; the encoder and decoder are trained jointly to protect it alongside the speech.
Although introduced in RADE V1, this mechanism has not previously been described in the literature.
The peak power term $(1-P_0)^2$ holds the peak transmit signal close to unit magnitude.
As the noise power is fixed for each training sequence, the distortion term then rewards the network for increasing the RMS power, and hence minimising PAPR.
The unity target also simplifies scaling the transmit signal for a digital to analog converter (DAC) or SSB transmitter.
 
A range of models were trained, sweeping the $N_c$ (number of carriers) hyper-parameter.
It was found that a reduced bandwidth gave better performance.
Using our design, the best results were obtained with a $N_c=14$ carrier waveform. 

\section{Frame Synchronisation}
\label{sec:frame_sync}

The RADE V2 OFDM frame (Fig. \ref{fig:ofdm_frame}) is two OFDM symbols long, leading to an ambiguity in where each frame starts.
In classical frame sync systems a unique set of symbols (a unique word) is placed somewhere in the frame to resolve this ambiguity and obtain frame sync.
This consumes power and bandwidth, and when combined with other overhead such as pilot symbols often requires aggregating several payload frames into one super-frame to obtain reasonable efficiency (e.g. RADE V1 frames are 120 \si{ms} long), increasing latency.

Our intuition is that sufficient residual frame synchronisation information exists in the received $\hat{\mathbf{z}}$ vectors to perform frame sync without any unique word symbols.

A simple ML network was developed that can perform frame sync on RADE V2 waveform.
It resolves the ambiguity of which time-step out of the two possibilities corresponds to correct frame alignment.
The network accepts a $d=56$ $\hat{\mathbf{z}}$ vector and outputs a binary classification indicating the probability of correct time alignment:
\begin{equation}
P_{sync} = F(\hat{\mathbf{z}})
\end{equation}
It is intended to operate after the fine timing, DFT, and quadrature de-mappings steps, and was trained on 100,000 $\hat{\mathbf{z}}$ vectors with a range of simulated channel impairments such as noise, multipath, timing and freq offsets.
It consists of two fully connected hidden layers of dimension 64 with ReLU activations, followed by a single sigmoid output ($56 \rightarrow 64 \rightarrow 64 \rightarrow 1$), a total of 7873 weights.
It is acceptable for frame sync to be fairly slow on low SNR channels (e.g. 100~\si{ms}) so we smooth $P_{sync}$ with an infinite impulse response (IIR) filter to provide a more robust indication of frame sync.
IIR filtered $P_{sync}$ statistics for both odd and even frame alignment are maintained, the largest indicating the correct frame alignment.
This system has been functionally and informally performance tested and obtains better than 99\% accuracy over a range of SNRs and simulated HF channels.
As there is no synchronisation term in the loss function, and the frame sync network was trained after the encoder and decoder, it exploits structure in the transmitted symbols that training produced for other reasons (Section~\ref{sec:structure}).

\section{Classical DSP}
\label{sec:classical_dsp}

In this section we describe the classical DSP algorithms employed for RADE V2. 
In RADE V1 we used known pilot symbols to assist with timing, frequency offset, valid signal detection, and SNR estimation.
However in RADE V2 there are no known symbols in each frame, so new algorithms were required.
We therefore perform these synchronisation functions using algorithms based on the autocorrelation of the cyclic prefix \cite{schmidl1997robust}\cite{vandebeek1997ml}.

\subsection{Timing Estimation}

\begin{figure} [h]
\caption{OFDM Symbol.
The samples in the shaded areas are identical but $M$ samples apart in time.}
\vspace{5mm}
\label{fig:fine_timing_feat}
\begin{center}
\begin{tikzpicture}[>=triangle 45,x=1.0cm,y=1.0cm]

\draw [<->] (1,6.5) -- (2,6.5); \draw [<->] (2,6.5) -- (5,6.5); \draw [<->] (4,8.5) -- (5,8.5);
\node[align=center] at (1.5,6.75) {$N_{cp}$};
\node[align=center] at (4.5,8.75) {$N_{cp}$};
\node[align=center] at (3.5,6.75) {$M$};
\draw [very thin,gray] (1,6.25) -- (1,6.75);
\draw [very thin,gray] (5,6.25) -- (5,6.75);
\draw [very thin,gray] (2,6.25) -- (2,6.75);
\draw [very thin,gray] (4,8.25) -- (4,8.75);
\draw [very thin,gray] (5,8.25) -- (5,8.75);

\filldraw[fill=lightgray] (1,7) rectangle (2,8);
\filldraw[fill=lightgray] (4,7) rectangle (5,8);

\draw (1,7) rectangle (5,8);
\draw (2,7) -- (2,8);
\node[align=left] at (0.5,7.5) {$y(n)$};
\draw [very thin,gray,->] (2,8.5) -- (2,8);
\node[align=center] at (2,8.75) {$n=0$};

\draw [->] (0.5,8.5) node[anchor=south east] {$y_{cp}(n)$} -- (1,8);
\draw [->] (5.5,8.5) node[anchor=south west] {$y_{m}(n)$} -- (5,8);

\end{tikzpicture}
\end{center}
\end{figure}
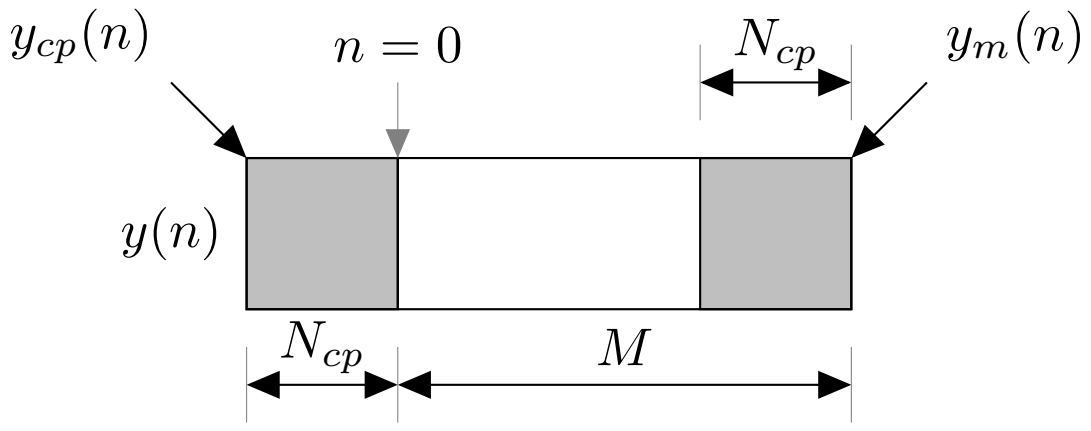

Consider the autocorrelation peaks of the OFDM symbol with cyclic prefix length $N_{cp}$ samples in Fig. \ref{fig:fine_timing_feat}.
The cyclic prefix $y_{cp}(n)$ is a direct copy of the end $y_m(n)$ of the current symbol.
With the correct timing estimate we would expect a strong autocorrelation peak at the lag of $M$ samples over a window $N_{cp}$ samples.
Given a complex received signal $y(n-\delta)$ with unknown fine timing offset $\delta$, we define, following \cite{vandebeek1997ml}, the autocorrelation $R_y(\hat{\delta})$ for each candidate estimate $\hat{\delta}$ of $\delta$:

\begin{equation}
\label{eq:timing_kernelb}
\begin{split}
y_{cp}(n) &= y(n-\delta+\hat{\delta}-N_{cp}) \\
y_m(n) &= y(n-\delta+\hat{\delta}-N_{cp}+M) \\
R_y(\hat{\delta}) &= \sum_{n=0}^{N_{cp}-1}y_{cp}(n)y_m^*(n) \\
\bar{R}_y(\hat{\delta}) &= \frac{2 R_y(\hat{\delta})}{|D(\hat{\delta})|} \\
                  D(\hat{\delta}) &= \sum_{n=0}^{N_{cp}-1}\left(|y_{cp}(n)|^2 + |y_m(n)|^2\right) \\
       \hat{\delta} &= 0,...,N_{cp}+M-1
\end{split}
\end{equation}

$\bar{R}_y$ is the normalised autocorrelation of the cyclic prefix of the current symbol, and is complex valued.
This is smoothed over time using an IIR filter to obtain $\tilde{R}_y$:
\begin{equation}
\tilde{R}_y = \tilde{R}_y\alpha + \bar{R}_y (1-\alpha) 
\end{equation}
where $\alpha<1$ is the filter coefficient.
The smoothing enhances peaks in $R_y$ while averaging out noise, at the expense of response (acquisition) time.
The fine timing estimate can be found by peak picking $|\tilde{R}_y|$.
The timing estimate $\hat{\delta}_m$ is the value of $\hat{\delta}$ that maximises $|\tilde{R}_y(\hat{\delta})|$:
\begin{equation}
\label{eq:autoc_max}
\hat{\delta}_m = \underset{\hat{\delta}}{\arg\max} \, |\tilde{R}_y(\hat{\delta})|
\end{equation}
Once in sync, a tracked timing estimate $\hat{\delta}_t$ follows $\hat{\delta}_m$ using a proportional plus integral (type 2) loop, updated once per symbol:
\begin{equation}
\label{eq:timing_pi}
\begin{split}
r &\leftarrow r + K_i(\hat{\delta}_m - \hat{\delta}_t) \\
\hat{\delta}_t &\leftarrow \hat{\delta}_t + r + K_p(\hat{\delta}_m - \hat{\delta}_t)
\end{split}
\end{equation}
where $r$ is the estimated timing drift in samples per symbol, $K_p=0.002$ and $K_i=2\times10^{-6}$.
The integrator learns the drift caused by an offset between the transmitter and receiver sample clocks, so a steady drift leaves no lag in $\hat{\delta}_t$, while the neural network handles the residual fine timing error (Section~\ref{sec:training}).
The integrator is frozen when no signal is detected, and $r$ is limited to $\pm 250$~ppm.
This meets the requirement of no significant loss with sample clock offsets of $\pm 125$~ppm, and the receiver synchronises and decodes at $\pm 250$~ppm \cite{freedv060}.

\subsection{Signal Present Detector}

In this section an algorithm to determine if a RADE V2 signal is present is presented.
It operates at the symbol rate, on low pass filtered (smoothed) samples of the autocorrelation of the received signal.
The smoothed samples are approximated as samples from a Rayleigh distributed random variable.

If $|\tilde{R}_y(\hat{\delta}_m)| > T_{sig}$, where $T_{sig}$ is a threshold, we conclude that a valid received signal is present.  

Consider $|\tilde{R}_y|$ when no signal and only channel noise is present:
\begin{equation}
\label{eq:noise_input}
y(n)=\frac{1}{\sqrt{2}}(\mathcal{N}(0,\sigma^2) + j\mathcal{N}(0,\sigma^2))
\end{equation}
The autocorrelation is calculated on a finite sequence of $N_{cp}-1$ samples so $\tilde{R}_y$ will have random fluctuations that are also normally distributed, but with a reduced variance.
The smoothing algorithm will also reduce the variance however by a similar argument the distribution will remain normally distributed.
The magnitude of a complex normally distributed variable is Rayleigh distributed, with cumulative distribution function (CDF):
\begin{equation}
\mathrm{CDF}(\nu) = 1 - e^{-\nu^2/(2 \sigma_r^2)}
\end{equation}
where $\sigma_r$ is the Rayleigh scale parameter. $\mathrm{CDF}(\nu)$ is the probability that a sample is less than $\nu$.
The probability of samples greater than $\nu$ is therefore $1-\mathrm{CDF}(\nu)$.
We define $P_f$ as the probability of a sample of $|\tilde{R}_y|$ greater than or equal to a signal detection threshold $T_{sig}$: 
\begin{equation}
\label{eq:prob_exceed_thresh}
P_f=\Pr(|\tilde{R}_y| > T_{sig}) = e^{-\frac{1}{2}(T_{sig}/\sigma_r)^2}
\end{equation}
This corresponds to a false detection of signal when only noise is present.
By rearranging (\ref{eq:prob_exceed_thresh}) we can set a threshold based on a user-defined probability of false detection:
\begin{equation}
\label{eq:thresh_prob}
T_{sig} = \sigma_r\sqrt{-2\mathrm{ln}P_f}
\end{equation}
The choice of $P_f$ is a trade off between a low probability of false detection, and the peak values of $|\tilde{R}_y|$ when the signal is present.
This result is equivalent to the Rayleigh constant false alarm rate (CFAR) detector \cite{kay1998detection}, well known from radar signal processing.

Note scale parameter $\sigma_r$ is not the standard deviation, despite using the $\sigma$ symbol.
It can be computed from the mean as:
\begin{equation}
\sigma_r = \frac{E[\tilde{R}_y]}{\sqrt{\pi/2}}
\end{equation}
The scale parameter $\sigma_r$ can be estimated from $\tilde{R}_y$ over all $\hat{\delta}$ for several past symbols in time, for example from a block or moving average of the mean.
Due to the normalisation properties of (\ref{eq:timing_kernelb}) and assuming a noise only input signal, $\sigma_r$ is a function only of the smoothing parameter $\alpha$.

When a signal is present the distribution of $|\tilde{R}_y|$ will no longer be Rayleigh due the presence of large correlation peaks when $\delta \approx \hat{\delta}$ and ``noise" from random signal correlations when $\delta \ne \hat{\delta}$.
The mean and hence estimated scale parameter $\sigma_r$ will increase, increasing the threshold $T_{sig}$ for a fixed $P_f$.
This effect caused poor performance in signal detection when a time varying threshold based on (\ref{eq:thresh_prob}) was used.

A fixed threshold algorithm was therefore adapted, with $T_{sig}$ set at design time using $\sigma_r$ for the no-signal case:
\begin{enumerate}
\item With no signal (only noise) the distribution will be Rayleigh, with only occasional peaks above $T_{sig}$.
\item The smoothing (IIR filter coeff $\alpha$) can be used to control $\sigma_r$, and trade off $P_f$ against acquisition time.
\item Acquisition time will be proportional to SNR, e.g. high SNR signals will sync sooner, a desirable property.
\item For low SNR signals $|\tilde{R}_y(\hat{\delta})|$ will fluctuate about the threshold, which can be addressed with a synchronisation state machine.
\end{enumerate}

\subsection{Frequency Offset Estimation}

An estimate of the frequency offset can be found from the phase of the peak value of Equation (\ref{eq:autoc_max}):
\begin{equation}
\hat{f} = -\frac{F_s \Delta_\phi}{2 \pi M}
\end{equation}
where $\Delta_\phi = \arg[\tilde{R}_y(\hat{\delta}_m)]$, which is the change in the angle of the cyclic prefix sequence over $M$ samples.
The largest frequency offset uniquely detectable can be determined by setting $\Delta_\phi = \pi$, which gives $f_{max} = \pm 31.25$ Hz.  

\subsection{Wrong Carrier Detection}
\label{sec:wrong_k}

The frequency offset estimate is unique over $\pm F_s/(2M)=\pm 31.25$~\si{Hz}.
Offsets of $f + kF_s/M$ for integer $k$ give the same phase of $\tilde{R}_y$, so the receiver can acquire $k$ carriers away from the correct alignment and decode garbled speech.
We detect $k=\pm 1$ using the frame to frame smoothness of the encoder output.
After removing the estimated offset $\hat{f}$, we compute the normalised autocorrelation of the received signal at a lag of one frame, $L=2(N_{cp}+M)$ samples, over the last $N_{wk}=16$ symbols:
\begin{equation}
\label{eq:wrong_k_rho}
\rho_{wk} = \frac{\mathrm{Re}\left\{\sum_n y(n)y^*(n-L)e^{-j2\pi \hat{f}L/F_s}\right\}}{\frac{1}{2}\sum_n \left(|y(n)|^2 + |y(n-L)|^2\right)}
\end{equation}
With correct carrier alignment $\rho_{wk} > 0$.
A residual offset of $k$ carriers rotates each carrier by $2\pi k L/M = 5\pi k$ radians per frame, so $\rho_{wk}$ changes sign for $k = \pm 1$ ($k=\pm 2$ is not detected).
In the \emph{idle} state (Section~\ref{sec:state_machine}) acquisition is vetoed while $\rho_{wk} < 0.08$, and in the \emph{sync} state an IIR smoothed $\rho_{wk}$ ($\alpha=0.96$) below $-0.05$ returns the receiver to \emph{idle}.
Offsets of 32 to 94~\si{Hz} are therefore detected and acquisition blocked, rather than decoded incorrectly.
While acquisition is vetoed, the sign of the phase slope $\angle\{R(L+d)R^*(L-d)\}/2d$, where $R(l)$ is the autocorrelation of the received signal at lag $l$ and $d=4$ samples lies inside the cyclic prefix, indicates whether the signal is above or below the correct frequency, giving the operator a tuning (mistune) indication.

\subsection{AGC}

Neural networks are sensitive to amplitude scaling, so some form of automatic gain control (AGC) is required.
The AGC maintains a persistent estimate of the total received power $P_y$ (signal plus noise), updated for every received sample $y(n)$ using a single-pole IIR filter:
\begin{equation}
P_y(n) = \alpha P_y(n-1) + (1-\alpha)|y(n)|^2
\end{equation}
with $\alpha=0.99875$, giving a time constant $\tau \approx 1/((1-\alpha)F_s) = 0.1$ \si{s}.
The gain applied to each received symbol is derived from this smoothed power estimate:
\begin{equation}
g = \mathrm{clip}\left(\frac{10^{T_{dB}/20}}{\sqrt{P_y(n)}}, 0.1, 10\right)
\end{equation}
where $T_{dB}=-3$~dB is the target RMS level. The peak power term in (\ref{eq:loss}) trains the transmit signal to a unit peak, so with a PAPR of about 3~dB the RMS level seen in training is about $-3$~dB; the AGC restores the received signal to this level.
The gain is limited to $0.1<g<10$ or $\pm 20$ \si{dB} about the nominal $g=1$.

Spot tests conducted over a range of channel types, channels gains and SNRs showed an increase in loss without AGC, and the ability of the AGC to restore loss to the default values despite various channels gains.
These results indicate no significant difference in performance on AWGN or MPP channels when AGC is applied over a range of signal levels.

\subsection{State Machine and End of Over Detection}
\label{sec:state_machine}

A state machine controls the overall state of the receiver.
There are two states \emph{idle} and \emph{sync}.
In \emph{sync} state $\hat{\mathbf{z}}$ vectors are decoded and sent to the FARGAN vocoder for synthesis.
Due to the training with a fixed per-sequence frequency and timing offsets, IIR smoothing of the timing $\hat{\delta}$ and freq offset $\hat{f}$ is employed to ensure gradual changes in the presence of noise and HF channel impairments.

The signal present detector is used to transition the state machine between \emph{idle} and \emph{sync} states.
Strong peaks in (\ref{eq:autoc_max}) are possible with isolated sine waves (i.e. spurious, non RADE V2 signals) which are common on the HF bands.
An additional ``sine wave" present detector based on the ratio of the maxima and minima of $|\tilde{R}_y(\hat{\delta})|$ is used to detect isolated sine waves and prevent decoding.

The end of a transmission can be difficult to distinguish from a fade. Detecting it allows the receiver to return to \emph{idle}, and stop decoding when no signal is present. To provide a clean transition to the \emph{idle} state an end of over (EOO) system has been added where the RADE V2 transmitter sends a known sequence of $P_{end}$ symbols at the end of transmission.
When an EOO sequence is detected at the receiver, the state machine transitions back to \emph{idle} and decoding stops.
 
For each received symbol, the channel impulse response $\hat{h}(n)$ is estimated by dividing the received frequency domain symbol by the known $P_{end}$ frequency domain symbol, then applying an IDFT:
\begin{equation}
\hat{H}(c) = \frac{Y(c)}{P_{end}(c)}, \qquad \hat{h}(n) = \mathrm{IDFT}\{\hat{H}\}(n)
\end{equation}
For a valid $P_{end}$ symbol the impulse response energy is confined within the cyclic prefix duration; for a regular data symbol it is spread across the full symbol period.
This approach is robust to fine timing errors and HF channel distortion.
The detection metric is the fraction of impulse response energy in the CP window:
\begin{equation}
\lambda = \frac{E_{cp}}{E_{total}}
\end{equation}
\begin{align}
E_{cp} &= \sum_{n=0}^{N_{cp}-1} |\hat{h}(n)|^2 + \sum_{n=M-N_{cp}}^{M-1} |\hat{h}(n)|^2 \\
E_{total} &= \sum_{n=0}^{M-1} |\hat{h}(n)|^2
\end{align}
The IDFT is circular, so paths arriving slightly earlier than the timing estimate (negative delays) wrap to the end of $\hat{h}(n)$. The second sum captures these, giving a window of $\pm N_{cp}$ samples about zero delay.
$\lambda$ is IIR smoothed to give $\tilde{\lambda}$, and EOO is declared when $\tilde{\lambda} > T_{EOO}$.

The EOO system works reasonably well on HF channels with decreasing performance as SNR drops. Failure cases are trapped by a timer that forces a transition to \emph{idle} if the ``signal detector" output is false for 1.5 \si{seconds}.  Rare false EOO detections result in a near immediate re-sync which is an acceptable trade off. 

\subsection{SNR Estimation}

It can be shown \cite{vandebeek1997ml} that $|\tilde{R}_y|$ from (\ref{eq:timing_kernelb}), evaluated at the timing peak $\hat{\delta}_m$, converges to:
\begin{equation}
\rho = \frac{P_s}{P_s + \sigma^2_\mathrm{eff}}
\end{equation}
where $P_s$ is the received signal power and $\sigma^2_\mathrm{eff}$ is the noise variance in the BPF bandwidth $B_\mathrm{bpf}$.
Note that $N_{cp}$ cancels, so the estimate is independent of CP length.
The BPF reduces wideband noise power to the signal bandwidth, so converting to SNR in a 3~kHz reference bandwidth and inverting gives:
\begin{equation}
\begin{split}
\widehat{\mathrm{SNR}}_\mathrm{bpf}\,[\mathrm{dB}] &= 10\log_{10}\!\left(\frac{\rho}{1-\rho}\right) \\
\widehat{\mathrm{SNR}}_{3\mathrm{k}}\,[\mathrm{dB}] &= \widehat{\mathrm{SNR}}_\mathrm{bpf} - 10\log_{10}\!\left(\frac{3000}{B_\mathrm{bpf}}\right)
\end{split}
\end{equation}
where $B_\mathrm{bpf} = 1.2\,(w_{N_c-1} - w_0)\,F_s / 2\pi$ and $w_k$ are the subcarrier angular frequencies in radians per sample, giving $B_\mathrm{bpf} \approx 975$~\si{Hz} and a bandwidth correction of about 4.9~\si{dB}.
Multipath fading reduces the CP correlation and causes the estimator to underestimate SNR; a linear correction derived empirically on the multipath good (MPG) channel (a two path Watterson channel, Appendix~\ref{sec:watterson}, with a delay of 0.5~ms and a Doppler spread of 0.07~Hz) is applied to compensate.
Over the $-5$ to $+5$~\si{dB} operating range the RMS error is 1.5~\si{dB} with a maximum error of 2.8~\si{dB}, optimised for the mid-range slow fading MPG channel.

\section{Evaluation}
\label{sec:evaluation}

This section describes the methods used to evaluate RADE V2.
Throughout, SNR is measured in a 3000~\si{Hz} noise bandwidth (SNR3k), the usual convention for HF voice, so waveforms of different bandwidths, such as SSB, RADE V1 and RADE V2, are compared at the same noise power spectral density $N_0$; equivalently, in dB, $\mathrm{SNR3k} = C/N_0 - 10\log_{10}3000$, where $C$ is the received signal power.

\subsection{Peak to Average Power Ratio}
\label{sec:papr}

\begin{figure}[h]
\caption{PAPR($q$) of RADE V2 for \emph{all.wav}: the power exceeded by a fraction $q$ of the samples, relative to the average power $P_{av}$. The left end is the peak PAPR, PAPR(0); the red point is the PAPR at 0.1\% CCDF, PAPR($10^{-3}$).}
\label{fig:papr_q}
\begin{center}
\includegraphics[width=0.48\textwidth]{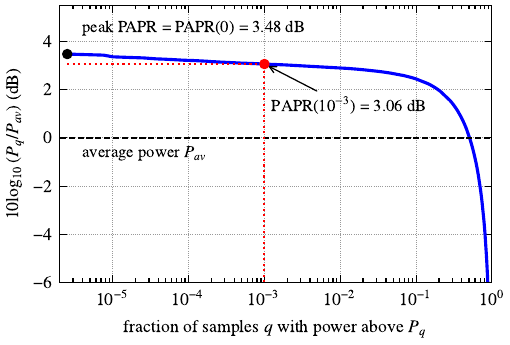}
\end{center}
\end{figure}

We define the PAPR as a function of $q$, the fraction of samples whose power exceeds $P_q$ (Fig.~\ref{fig:papr_q}):
\begin{equation}
\label{eq:papr}
\mathrm{PAPR}(q) = 10\log_{10}\frac{P_q}{\frac{1}{N}\sum_{n=0}^{N-1}|x(n)|^2}
\end{equation}
where $N$ is the number of samples in the signal $x(n)$, and the denominator is the average power $P_{av}$.
We note that $P_0$, the power exceeded by no samples, is the peak power held at unity by the peak power term of the loss (\ref{eq:loss}), so the \emph{peak PAPR} is:
\begin{equation}
\label{eq:peak_papr}
\mathrm{PAPR}(0) = 10\log_{10}\frac{\max_{0 \le n \le N-1} |x(n)|^2}{P_{av}}
\end{equation}
The \emph{PAPR at 0.1\% CCDF}, a common metric for OFDM signals, is PAPR($10^{-3}$), the level exceeded 0.1\% of the time, where CCDF denotes the complementary cumulative distribution function.
However, this level is exceeded every 1000 samples (8 times a second at $F_s=8000$~\si{Hz}).
In typical SSB transmitters the automatic level control (ALC) has a fast attack and slow release, so it responds to these brief peaks and holds the gain down, reducing the RMS transmit power.
We therefore use the peak PAPR in this paper, and quote both in Table~\ref{tab:papr} for comparison with the OFDM literature.

Table \ref{tab:papr} lists the PAPR of RADE V1 and RADE V2 for the 56 second test file \emph{all.wav}, with both signals constrained by a simulated SSB filter (roughly 300-2700 \si{Hz}).
The PAPR varies with source material by a fraction of a \si{dB}.
For comparison, a typical OFDM signal for digital data with no PAPR reduction has a PAPR at 0.1\% CCDF of 10--12~\si{dB} \cite{rahmatallah2013peak}.
This demonstrates the significant improvements in PAPR we have achieved through training to minimise PAPR.

\begin{table} [h]
\caption{PAPR for \emph{all.wav}.}
\label{tab:papr}
\centering
\begin{tabular}{ c | c | c}
 \hline
 Waveform & Peak PAPR (\si{dB}) & PAPR at 0.1\% CCDF (\si{dB}) \\
 \hline
 RADE V1 & 4.20 & 3.28 \\
 RADE V2 & 3.48 & 3.06 \\
 \hline
\end{tabular}
\end{table}

\subsection{Loss function}

An objective system for evaluation is useful during waveform prototyping and development.
An evaluation system  was devised that uses the inference tool to plot loss from Eq. (\ref{eq:loss}) (with the peak power and BPSK data terms removed) versus SNR.
Tests are performed in the time domain, including multipath fading, ISI, cyclic prefix insertion, and (for RADE V1) pilot insertion and DSP (least squares) equalisation.
For the RADE V1 curves genie (ideal) timing estimation is assumed. Spot checks of RADE V1 indicate the inclusion of the timing estimator has no measurable effect on loss versus SNR.
Ten minutes of speech extracted from the Librispeech dataset \cite{panayotov2015librispeech} is used for each test point.
As RADE V1 and the latest models have a different PAPR (Section~\ref{sec:papr}), peak signal to noise ratio (PNR) where $\mathrm{PNR}=\mathrm{SNR}+\mathrm{PAPR}(0)$ is used for the x-axis.
This takes into account the reduction in SNR at the receiver due to PAPR, given the same transmitter peak power and channel noise power.

The classical DSP equalisation used in RADE V1 has a 1~dB overhead due to pilot symbol injection, and experiments with digital PSK symbols suggests a 2~dB loss due to estimator noise across a range of SNRs.
This suggests a 3~\si{dB} gain target for a comparable system without pilot symbols.

\begin{figure}[h]
\caption{Loss versus SNR and PNR for various RADE V1, and RADE V2 without (Genie) and with (rx2) estimators.}
\label{fig:260203_inf_loss_SNR3k_models}
\begin{center}
\scalebox{0.9}{\input {260203_inf_loss_SNR3k_models.tex}}
\scalebox{0.9}{\input {260203_inf_loss_PNR3k_models.tex}}
\end{center}
\end{figure}
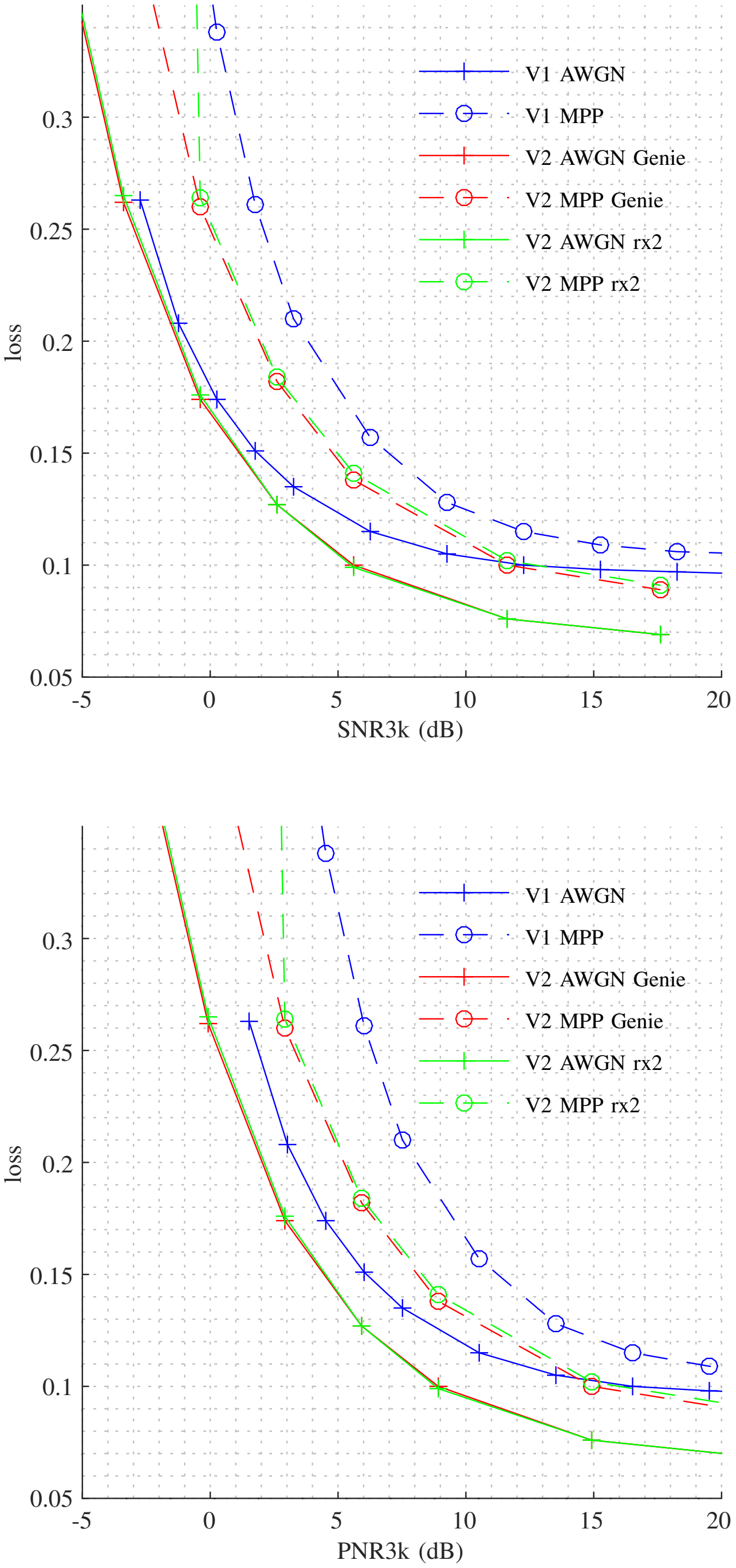

Loss versus SNR/PNR curves are plotted in Figure \ref{fig:260203_inf_loss_SNR3k_models} for the following conditions:
\begin{itemize}
\item RADE V1.
\item RADE V2 with no timing estimator, state machine, or frequency offset estimator (labelled Genie).
\item RADE V2 with real world estimators and state machine (labelled rx2).
\item All waveforms were plotted for AWGN and MPP channels. We define MPP as a two path Watterson channel (Appendix~\ref{sec:watterson}) with a delay of 2~ms between paths and a Doppler spread of 0.7~Hz, the $2\sigma$ width of the Gaussian Doppler power spectrum of each path\footnote{The MPP channel in \cite{rowe2025autoencoder} was specified as 1~Hz, however an error in the simulation code \cite{codec2_issue76} meant the realised spread was 0.7~Hz. As all waveforms were compared on the same channel, relative results are unaffected.}.
\end{itemize}

The V2 250725 curves with (labelled \emph{rx2}) and without (labelled \emph{Genie}) estimators are coincident, showing the estimator algorithms have a small impact on performance.

The high loss on the green V2 curve at less than -1 \si{dB} is a measurement artefact due to the state machine occasionally falling out of sync at low SNRs; decoded audio is still possible as it recovers and re-syncs.

Examining the AWGN curves on the loss versus SNR plot, for any SNR above 5 \si{dB}, the loss of V2 is less than V1.

The performance target for V2 was 3 \si{dB} over V1. 
Taking into account the PAPR gains (loss versus PNR curve), gains over V1 of approximately 2.5 \si{dB} can be observed at low PNRs on the MPP curves, and over 3 \si{dB} at high SNRs, where the high SNR asymptotic loss of V2 is significantly lower.

\subsection{ASR Word Error Rate}

\begin{figure}[h]
\caption{Word error rate \% versus SNR for simulated AWGN and MPP channels, with clean and FARGAN with clean features as controls. The label SNR3k denotes all signals normalised to a 3000 Hz noise bandwidth.}
\label{fig:260702_wer}
\begin{center}
\scalebox{0.9}{\input {260704_wer.tex}}
\end{center}
\end{figure}
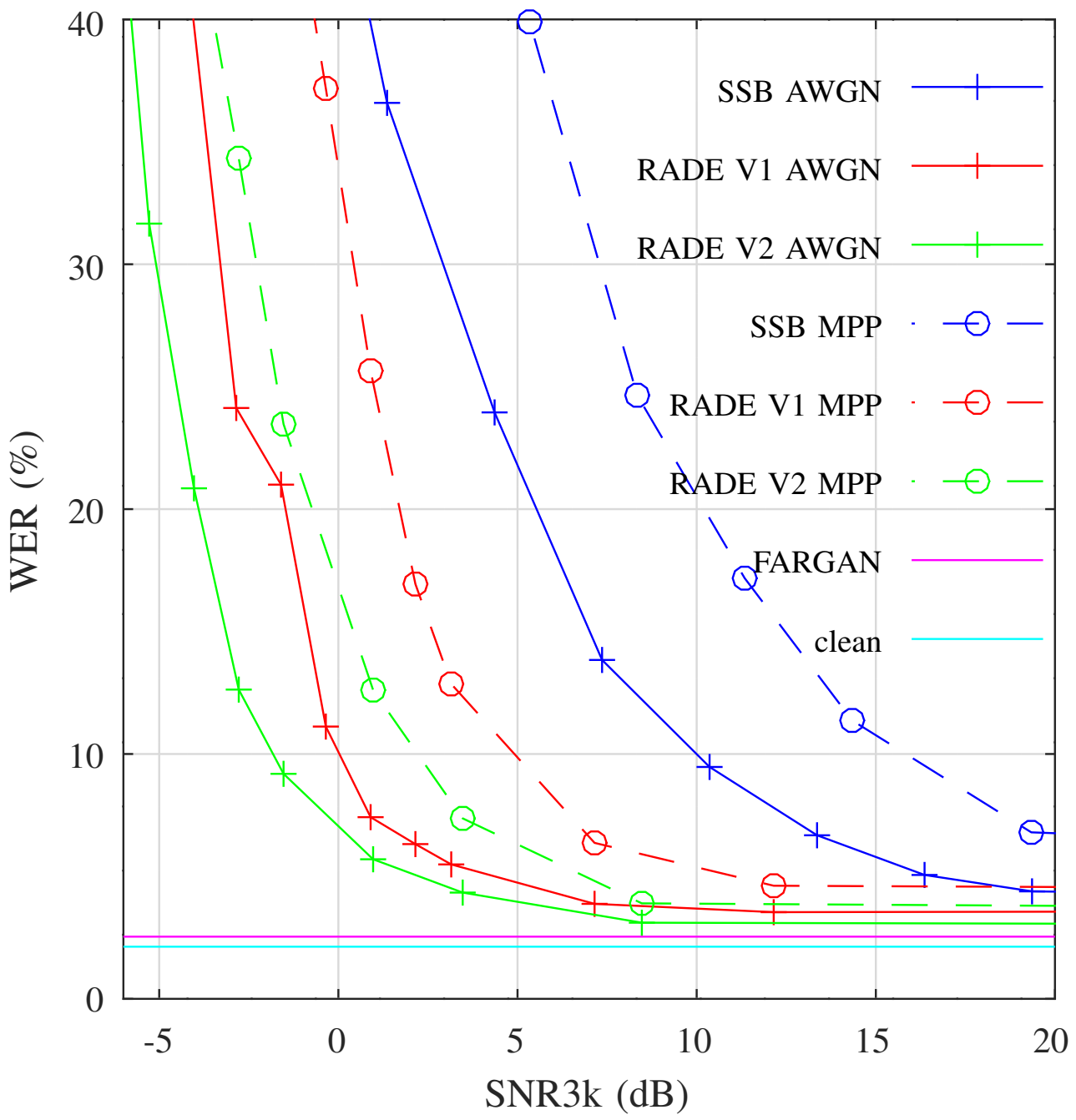

We have returned to the use of Automatic Speech Recognition (ASR) used in \cite{rowe2025autoencoder} to evaluate the performance of RADE V2.
Two hundred samples (25 minutes) from the Librispeech dataset were passed through SSB, RADE V1 and V2 at a range of SNRs, then post processed by the Whisper ASR system~\cite{radford2022robustspeechrecognitionlargescale}, and the Word Error Rate (WER) measured (Fig.~\ref{fig:260702_wer}).
SSB was simulated by band limiting the input speech to 300-2700~Hz, and applying Hilbert compression such that the mean PAPR was 7.4~dB.
The MPP channel was simulated using the time domain Watterson model Eq. (\ref{eq:watterson_model}).
The Librispeech speech and Watterson model $G_1$ and $G_2$ datasets used for the evaluation were not part of the training dataset.
As per the loss curves both the V1 and V2 simulations were performed using ``genie" (ideal) timing estimators, frame synchronisation, and 0 \si{Hz} coarse frequency offset to simplify ASR time alignment by removing variable frame sync delay and re-sync issues at low SNRs. 
Whisper is trained on wideband speech, the SSB bandwidth limitation (300–2700 Hz) may mean sub-optimal performance for SSB.
LibriSpeech samples are typically much harder to understand than typical radio vocabulary (callsigns, signal reports), making this dataset more challenging than typical use cases.

We consider two thresholds (a) Link closure at 30\% WER - the point where barely intelligible speech can be sent over the system and (b) Good intelligibility at 10\% WER, effortless communication.
The results at these thresholds are presented in Table \ref{tab:wer}.

The 3~\si{dB} gain target of V2 over V1 at low SNRs is supported by these results (about 2~dB at the receiver, plus about 1~dB from the lower PAPR), and they suggest remarkably high gains over SSB (e.g. 9.6~\si{dB} at 30\% WER for the MPP channel).
At high SNRs, intelligibility is high for all waveforms, however it should be noted the WER tests focus on intelligibility and do not resolve subjective speech quality.
These results are based on the SNR at the receiver, and exclude potential PAPR improvements (Section~\ref{sec:papr}).
For the same peak power transmitter, RADE V2 has a mean signal power about 4~dB higher than SSB at the receiver (a PAPR of 3.5~dB compared to 7.4~dB), leading to an additional 4~dB improvement in the link. Our simulation results are conservative: at the output of an IC-7300 transmitting at 100~W peak power, we measured an average power of 54~W for RADE V2, compared to 12.5~W for SSB using the radio's speech compressor (a PAPR of 11.1~dB), a real world 6.3~dB mean power advantage of RADE V2 over SSB \cite{freedv060}.

\input{wer_table}

\subsection{Occupied Bandwidth}
\label{sec:obw}

\begin{figure}[h]
\caption{Power spectrum of RADE V1 (top) and RADE V2 (bottom) for \emph{all.wav} with the simulated SSB filter. The red lines mark the 99\% power occupied bandwidth (10~\si{Hz} RBW). RADE V1 has the flat top typical of OFDM, while RADE V2 has a tapered spectrum (Section~\ref{sec:conclusion}).}
\label{fig:radev1v2_psd}
\begin{center}
\includegraphics[width=0.48\textwidth]{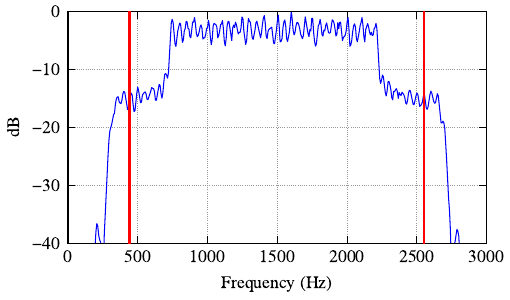}
\includegraphics[width=0.48\textwidth]{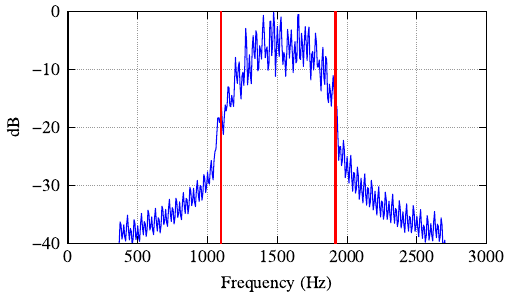}
\end{center}
\end{figure}

Table \ref{tab:obw} compares the 99\% power occupied bandwidth (OBW) of RADE V1 and RADE V2, for the same signals as Table \ref{tab:papr}.
The OBW was measured using a 10~\si{Hz} resolution bandwidth (RBW), about 1\% of the RADE V2 OBW, following the ITU definition of occupied bandwidth (0.5\% of the power excluded at each band edge) \cite{itu_rr2024}.
Figure \ref{fig:radev1v2_psd} plots the power spectrum of both waveforms, the RADE V2 signal is considerably cleaner and its OBW is not dependent on the SSB transmit filter.
Measurements of real transmitters gave an OBW of 806~\si{Hz} (10~\si{Hz} RBW) and 857~\si{Hz} (100~\si{Hz} RBW), consistent with simulation at the same RBW \cite{freedv060}.

\begin{table} [h]
\caption{99\% power occupied bandwidth (10~\textnormal{Hz} RBW) for \emph{all.wav}.}
\label{tab:obw}
\centering
\begin{tabular}{ c | r }
 \hline
 Waveform & OBW (\si{Hz}) \\
 \hline
 RADE V1 & 2110 \\
 RADE V2 & 822 \\
 \hline
\end{tabular}
\end{table}

\subsection{Emergent Pilot Information}
\label{sec:structure}

\begin{figure}[h]
\caption{Unmodulated fraction $S_{c,p}$ (\ref{eq:steady}) of the RADE V2 transmitted QAM symbols for each carrier $c$, for the first and second symbol of each frame, oriented as Fig.~\ref{fig:ofdm_frame} (time across, frequency up). Carriers 3, 6, 9 and 12 of the second symbol are mostly unmodulated (pilot-like), but retain some modulation.}
\label{fig:steady}
\begin{center}
\includegraphics[width=0.22\textwidth]{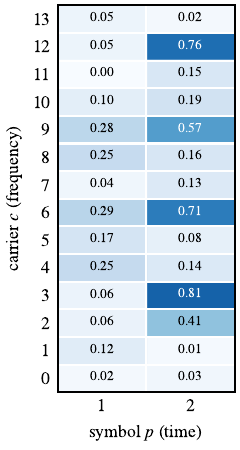}
\end{center}
\end{figure}

Although no pilot or unique word symbols are inserted at design time, analysis of the transmitted symbols shows some structure.
For each carrier $c$ and symbol position $p=1,2$ within the frame, we compute the unmodulated fraction of the power of the transmitted QAM symbols $q_{c,p}$:
\begin{equation}
\label{eq:steady}
S_{c,p} = \frac{|E[q_{c,p}]|^2}{E[|q_{c,p}|^2]}
\end{equation}
where $E[\cdot]$ is the mean over all frames of the 56 second test file \emph{all.wav}, so $S_{c,p}$ is the fraction of the power at carrier $c$ and symbol position $p$ that is the same in every frame.
A randomly modulated symbol has $S_{c,p} \approx 0$, and an unmodulated symbol, such as a classical pilot, has $S_{c,p}=1$.
For RADE V2, carriers 3, 6, 9 and 12 of the second symbol in each frame have unmodulated fractions of 0.57 to 0.81, compared to 0.41 or less for all other carriers and symbols (Fig.~\ref{fig:steady}).
In total 27\% of the transmitted power is in unmodulated components, about half of it on these four carriers, comparable to the 1~dB pilot overhead of RADE V1. Training appears to have converged on a pilot power similar to classical design, although as the pilot-like symbols also carry information (below), it is not pure overhead.

\begin{figure}[h]
\centering
\includegraphics[width=\columnwidth]{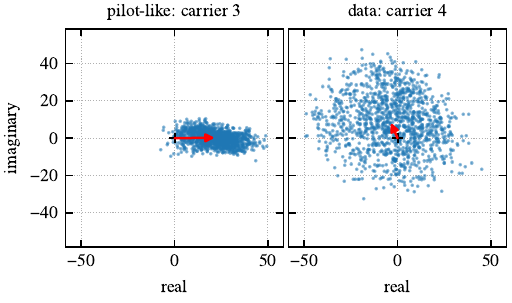}
\caption{Transmitted QAM symbols over all frames at a pilot-like position (symbol 2, carrier 3) and a data position (symbol 2, carrier 4). The red arrow is the mean phasor, the unmodulated component $m_{c,p}$.}
\label{fig:scatter}
\end{figure}

Unlike classical modem design, where carriers are either pilots or data, these carriers are a mixture of unmodulated pilot-like and modulated components, with the balance between the two emerging from training.
Earlier end-to-end OFDM systems for digital data have learned a superimposed reference spread over all symbols, by shifting the centre of the constellation \cite{felix2018ofdm}, or have been constrained to a zero mean constellation \cite{aoudia2020pilotless}; in RADE V2 the reference is concentrated on four positions in each frame.
Fig.~\ref{fig:scatter} shows the symbols at a pilot-like position over all frames: they have a constant phase component, the mean phasor, with residual co-modulation that is mostly, but not entirely, in phase with it, whereas a data position has no fixed phase.
Replacing the pilot-like symbols with their mean, which strips their modulation, increases the loss from 0.099 to 0.22 (AWGN, SNR3k 8.6~dB), so the modulated component carries useful information rather than being training noise.

Two ablation tests give some indication of the role of this structure.

In the first test, removing the unmodulated components from the input of the frame sync network (Section~\ref{sec:frame_sync}) reduces its output for the correct alignment from 0.92 to 0.66, suggesting the frame sync network largely detects this structure.

In the second test, we modify only the unmodulated component $m_{c,p}=E[q_{c,p}]$ of the transmitted symbols at the four pilot-like positions, leaving their modulation intact: removing it ($q_{c,p}-m_{c,p}$), inverting it ($q_{c,p}-2m_{c,p}$, which preserves the symbol power), or rotating it by $90^\circ$ ($q_{c,p}-m_{c,p}+jm_{c,p}$).
As a control, identical perturbations are applied to four neighbouring positions that are mostly modulated (carriers 4, 7, 10 and 13 of the second symbol).
Table~\ref{tab:zero} shows the loss on the AWGN channel at an SNR of 8.6~dB.
Perturbing the pilot-like positions causes decoding to break down, while the same perturbations at the control positions cause much less degradation.
The inversion is the most damaging, consistent with the decoder using these components as a phase reference.
Similar results were obtained on the MPP channel, and with a 2~Hz frequency offset.

In summary, there is some evidence of emergent pilot information in the transmitted waveform, although as the networks are non-linear, ablation tests of this kind are indicative only.
The unmodulated components are confined to the second symbol of each frame, which breaks the symmetry between the two possible frame alignments, and appears to be what makes frame synchronisation without unique words possible.
The second test suggests the decoder also uses them as a phase reference for equalisation.
Neither property was engineered.
The decoder's use of the unmodulated components as a phase reference is plausibly why they emerge, as training includes random phase, frequency and timing offsets, whereas their benefit for frame synchronisation, which was trained afterwards, appears to be a fortunate side effect.

The auxiliary data symbol $b$ (Section~\ref{sec:design}), one BPSK symbol per frame, also appears as structure in the transmitted symbols.
Encoding the same speech with $b$ and with $-b$, we compute the change in each transmitted symbol, the fixed pattern $d_{c,p}$ that best describes the change (the spreading code), and the fraction $D$ of the change explained by that pattern:
\begin{equation}
\label{eq:spread}
\begin{split}
\Delta_{c,p} &= \frac{q_{c,p}(b)-q_{c,p}(-b)}{2}, \quad d_{c,p} = E[b\,\Delta_{c,p}] \\
D &= \frac{\sum_{c,p} |d_{c,p}|^2}{\sum_{c,p} E[|\Delta_{c,p}|^2]}
\end{split}
\end{equation}
For RADE V2 $D=0.96$, so the network transmits $b$ as $b\,d_{c,p}$, a fixed antipodal pattern, in effect a learned frequency domain spreading code.
Learned multicarrier systems for digital data have also found codewords spread across carriers, giving frequency diversity \cite{luong2020multicarrier}; in RADE V2 the code emerges alongside the speech, sharing the same symbols.
The pattern lies entirely on the first symbol of each frame, spread across all 14 carriers, and uses 2.7\% of the transmitted power.
As the pilot-like components are on the second symbol, training has separated the auxiliary data and the phase reference in time.
Removing the pattern from the transmitted symbols raises the decoder's bit error rate for $b$ to 0.5, and a linear matched filter using the pattern detects $b$ almost as well as the decoder.
Detection is coherent, relative to the second symbol: rotating the whole frame has no effect, but rotating either symbol alone by $180^\circ$ inverts $b$, as for a classical data symbol detected against an adjacent pilot symbol.
Spreading $b$ across all carriers may provide frequency diversity on multipath channels, without the delay of coding over several frames, but we have not tested this.

\begin{table} [h]
\caption{Loss when the unmodulated component $m_{c,p}$ of four symbols per frame is modified, at the pilot-like positions and at control positions (AWGN, \textnormal{SNR3k} 8.6~\textnormal{dB}).}
\label{tab:zero}
\centering
\begin{tabular}{ l | c | c }
 \hline
 Modification of $m_{c,p}$ & Pilot-like positions & Control positions \\
 \hline
 None & 0.099 & 0.099 \\
 Removed & 3.18 & 0.22 \\
 Inverted & 11.3 & 1.37 \\
 Rotated $90^\circ$ & 3.38 & 1.02 \\
 \hline
\end{tabular}
\end{table}

\subsection{PAPR Reduction}
\label{sec:papr_analysis}

Using ablation tests similar to Section~\ref{sec:structure}, we examine how the network achieves its low PAPR; as in that section, these tests are indicative only.

In the first test, the weakest carriers, at the edges of the band (Fig.~\ref{fig:radev1v2_psd}), are zeroed at the encoder output in order of increasing power (Table~\ref{tab:papr_zero}). Zeroing carriers 0 and 1, which carry 1.2\% of the transmitted power, leaves the loss unchanged but increases the peak PAPR from 3.3 to 5.2~dB. Zeroing further edge carriers continues to increase the PAPR, with a modest increase in loss. The weakest carriers therefore carry little information, but help control the PAPR, analogous to tone reservation in classical OFDM systems \cite{rahmatallah2013peak}.
In terms of efficiency, carriers 0 and 1 use 1.2\% (0.05~dB) of the transmitted power to reduce the PAPR by 1.9~dB.

In the second test, we resynthesise the transmitted OFDM signal (before the transmit filter, peak PAPR 3.3~dB) with the learned carrier amplitudes or phases replaced. With the learned amplitudes but random phases, the peak PAPR is 9.6~dB; with the learned phases but equal carrier amplitudes, 8.1~dB; and for Gaussian noise with the same spectral taper, 10.7~dB. Neither the spectral taper nor the phases alone explain the low PAPR.
Both the pilot-like and the data symbols take part in this shaping: replacing the pilot-like symbols of Section~\ref{sec:structure} with their mean raises the peak PAPR from 3.3 to 6.6~dB, similar to the same change at the control positions.

In summary, the low PAPR of RADE V2 appears to result from joint shaping of the amplitudes and phases of the carriers in each OFDM symbol, with the weakest edge carriers acting much like reserved tones. The goal of a low PAPR was directed through the peak power term in the loss (Section~\ref{sec:training}), but the solution was not: the reserved tone like edge carriers and joint shaping were found by training.

\begin{table} [h]
\caption{Loss and peak PAPR with the weakest carriers zeroed at the encoder output (AWGN, \textnormal{SNR3k} 8.6~\textnormal{dB}).}
\label{tab:papr_zero}
\centering
\begin{tabular}{ l | c | c | c }
 \hline
 Carriers zeroed & Power & Loss & Peak PAPR (dB) \\
 \hline
 None & -- & 0.099 & 3.3 \\
 0, 1 & 1.2\% & 0.098 & 5.2 \\
 0, 1, 13 & 2.2\% & 0.100 & 5.4 \\
 0, 1, 2, 13 & 4.8\% & 0.109 & 5.5 \\
 \hline
\end{tabular}
\end{table}

\subsection{Over the Air Tests}

To test RADE V2 over real HF channels we employed the same crowd sourcing techniques as V1 \cite{rowe2025autoencoder}.
Licensed Amateur Radio operators from around the world were invited to record a 10\nobreakdash-60 second input sample of their own voice. 
This was converted to a RADE V1 and V2 waveform sample, and concatenated with a Hilbert-compressed version of the same input sample to emulate an analog SSB signal with a 6\nobreakdash-8~dB PAPR.
Participants then played the concatenated sample through their SSB transmitters over real world HF Radio channels to remote KiwiSDR receivers of their choice (KiwiSDRs are SSB radio receivers that are connected to the public Internet). 
The received off air signal was processed to obtain a file of SSB and RADE output speech samples, and an estimate of channel SNR. 
The use of stored files enabled the same Tx signal to be transmitted to different KiwiSDR receivers under different channel conditions, and different transmit power levels.
Fifty Eight tests were performed in English, Japanese and Spanish over a variety of HF channels of up to 14,000~km (e.g. direct transmission from North America to Australia).
These tests established the functional goal of demonstrating that RADE V2 works (classical DSP and ML subsystems) over real world HF channels.
Participants were asked to rank (unblinded) each sample and a simple binomial statistical test applied (Table \ref{tab:ota_table}).
There was a clear preference for both RADE V1 and V2 over SSB ($p < 0.001$), however the preference for V2 over V1 did not reach statistical significance ($p = 0.12$).
This result is expected, a 3~\si{dB} difference is difficult for the human ear to resolve, especially over real world non-stationary HF channels.
Within statistical limits, the ranking is consistent with the simulation results above.

\input ota_table.tex

\section{Conclusion}
\label{sec:conclusion}

We have presented RADE V2, a radio autoencoder for speech over HF radio with an occupied bandwidth of 820~\si{Hz}, a peak PAPR of 3.5~\si{dB}, and a frame size of just 40~\si{ms}, giving very low algorithmic delay. Compared to RADE V1, it performs approximately 3~\si{dB} better at low SNRs, with a much narrower and cleaner spectrum, a lower PAPR, and lower latency.
It is remarkable that the same core encoder/decoder design first used for DRED \cite{valin2024dred} works so well despite having absorbed several more classical DSP signal processing functions.

The RADE V2 design fixes a time-frequency canvas of QAM symbols: an OFDM waveform with a given number of carriers, carrier spacing, cyclic prefix and frame size, together with the loss function and training data.
No symbols are allocated as pilots or unique words.
Within this canvas, aspects of the waveform that are normally engineered by hand have emerged from training: where to place synchronisation information and how much power to allocate to it, the balance between pilot-like and modulated components in each symbol, the placement of the auxiliary data, spread across the carriers of the other symbol in each frame, and the use of the weakest carriers to control the PAPR.
In classical OFDM systems the designer allocates reference signals, synchronisation signals and data to positions in the time-frequency grid; in RADE V2 this allocation is learned.
We direct the training through the loss function and the training data, for example the peak power term and the random phase, frequency and timing offsets of the channel model, and the network engineers the solution.

Given this canvas, the network could have chosen a non-coherent design, such as frequency shift keying or differential phase encoding, or a mixture of modulation schemes across the carriers.
The analysis in Section~\ref{sec:structure} suggests it has instead converged on a pilot-assisted coherent design, similar to classical modems for the same type of channel: four symbols in each frame have a constant phase component, the decoder appears to use them as a phase reference, and they make frame synchronisation without unique words possible.
This structure is not visible in the constellation of all symbols, but is clear when each position in the canvas is examined separately.
Training has also converged on a similar cost: the power allocated to these components is comparable to the 1~dB pilot overhead of RADE V1, suggesting classical design and training have arrived at about the same price for a phase reference on this channel, although as the pilot-like symbols also carry information and take part in the PAPR shaping, they are not pure overhead.
The 3~dB improvement over RADE V1 therefore comes from elsewhere: about 1~dB from the lower PAPR, and about 2~dB at the receiver (Table~\ref{tab:wer}), for example from joint estimation of the channel phase with the other signal processing functions.

The remarkably narrow 820~Hz bandwidth is consistent with a pilot-assisted coherent waveform.
During training, we swept the number of carriers and found that a reduced bandwidth gave better performance (Section~\ref{sec:training}).
For low SNR AWGN channels, the Shannon-Hartley theorem suggests the capacity is nearly independent of bandwidth, increasing only slowly towards $P/(N_0 \ln 2)$ as the bandwidth grows, where $P$ is the signal power and $N_0$ the noise power spectral density.
However with pilot-assisted coherent detection, a wider bandwidth requires more pilot-like components to track the multipath channel across frequency, each with less power and therefore a noisier phase reference at low SNR.
We suggest this favours the narrowest bandwidth that can carry the information.

The generation of low PAPR, narrow band signals without significant intermodulation products (IMD) is a long standing problem for both analog and digital HF speech systems \cite{thomas1972intelligibility}\cite{sabin1995single}\cite{hershberger2014cessb}.
In the case of analog SSB, the bandpass filtering that follows Hilbert compression restores the peaks of the signal, leaving over-driving the PA as a common alternative for further reduction of PAPR.
This generates wideband IMD (third order products occupy roughly three times the signal bandwidth, e.g. $\approx 7200$~\si{Hz} for a $2400$~\si{Hz} signal) and lowers intelligibility.
The problem is compounded by the poor two tone IMD specifications (e.g. $30$~\si{dB} at 100~\si{W} peak envelope power (PEP))\cite{arrl_ic7300_2016} of typical PAs in Amateur Radio transmitters.
Using radios with conventional SSB filters, compressed SSB has a PAPR of around 6--8~\si{dB} in our simulations, and higher on real radios (11.1~\si{dB} measured on an IC-7300 using its speech compressor \cite{freedv060}), although modern software defined radios (SDRs) employing controlled envelope SSB (CESSB) \cite{hershberger2014cessb} can obtain better results without over driving the PA.
Classical OFDM digital voice systems face the same problem, and typically reduce the PAPR by clipping, which adds distortion, or by tone reservation, which uses carriers that would otherwise carry data \cite{rahmatallah2013peak}.

The RADE V2 signal is narrowband ($\approx 820$~\si{Hz}) and low PAPR (3.48~\si{dB}) at baseband.
It fits comfortably inside the bandwidth of a typical SSB filter, so there is little regrowth of the magnitude peaks, and it does not require the PA to be over-driven. Measurements at the output of IC-7200 and IC-7300 transceivers confirm this: the transmit filtering added only 0.2 to 0.5~\si{dB} to the PAPR, and near full drive the measured peak PAPR of 3.5~\si{dB} matched simulation \cite{freedv060}.
Furthermore, the narrowband waveform generates only narrowband IMD products (e.g. $820 \times 3 \approx 2460$~\si{Hz}), even when used with PAs with poor IMD performance, further relieving interference to other users even if over-driven.

The low PAPR of RADE V2 results from joint shaping of the amplitudes and phases of the carriers in each OFDM symbol (Section~\ref{sec:papr_analysis}).
The weakest carriers, at the band edges, carry little information but help control the PAPR, much like tone reservation, a classical OFDM technique that would otherwise be engineered by hand.
Analog SSB also uses a "multi-tone" waveform (e.g. pitch harmonics) but must keep the phase alignment constant for several 100~\si{ms} to articulate a formant in time.
Due to the orthogonality of adjacent OFDM time domain symbols, RADE V2 is free to change phases rapidly at symbol boundaries, in order to convey voice information and simultaneously minimise PAPR.

RADE V2 is part of a continuum of learning system design from data in speech and radio communications: from hand designed quantisers such as A-law and $\mu$-law, to scalar quantisers optimised for the distribution of the signal, vector quantisers that exploit the structure between dimensions, and end to end ML source coding \cite{valin2024dred,rowe2025autoencoder}.
With RADE V2, key aspects of the waveform itself now emerge from training.
Unlike digital data, conveying speech over the HF channel has no known exact or tractable solution.
At each step, learning from data has replaced model based approximations (classical vocoders) and error handling borrowed from data systems (FEC and interleavers), enabling joint optimisation of the entire system and significant performance gains.

The over the air tests reported here were unblinded, and WER measures intelligibility rather than speech quality.
Formal subjective listening tests comparing RADE V1, RADE V2 and analog SSB over a range of channel conditions were beyond the resources of this project, and are an important area for further work.

The reference implementation of RADE V1 and V2 in Python, including the trained models (RADE V2 model 250725), the training and evaluation scripts, and the tools used for the results in this paper (e.g. \emph{obw.py} for the OBW measurements), is available from the \texttt{radae} repository \cite{radae_repo}. A C port of the RADE V1 and V2 transmitter and receiver, intended for integration into applications, is available at \url{https://github.com/freedv/rade_c}.

\section{Acknowledgements}

Thank you Jean-Marc Valin for suggesting and prototyping the classical DSP fine timing and frequency offset estimation algorithm based on the autocorrelation of the cyclic prefix.
Thanks to Rick W7YC, Kanda JH0PCF, Yuichi JH0VEQ and Take JS1MAV for their assistance in the over the air tests, to Rick W7YC and Helmut DC6NY for the occupied bandwidth measurements, and to Taku JK1GPC and Babis SV1UH for pioneering the SDR based method of measuring PAPR at the transmitter output. Thanks also to Mooneer K6AQ for integrating RADE V2 into FreeDV GUI, which was used for several of these measurements.

Claude (Anthropic) was used as a research and writing assistant.
It proposed the EOO detection algorithm, which was developed jointly with the author; the wrong carrier detector was developed jointly with Claude, and the SNR estimator with its assistance.
Claude also implemented and ran analysis experiments under the author's direction, including those in Sections~\ref{sec:structure} and \ref{sec:papr_analysis}, generated figures, and assisted with editing the text.
The author reviewed all content and takes full responsibility for it.

\appendices

\section{Training and Run time HF model}
\label{sec:watterson}

In the Watterson HF channel (multipath) model, $d$ is the delay spread in seconds, and $G_1$ and $G_2$ are two random, independent, slowly evolving complex channel gains that model the amplitude and phase shift of the two paths \cite{itu1487}.
\begin{equation}
\label{eq:watterson_model}
\begin{split}
y(t) &= G_1x(t) + G_2x(t-d) \\
y(n) &= G_1x(n) + G_2x(n-dF_s) \\
Y(z) &= G_1X(z) + G_2X(z)z^{-dF_s} \\
H(z) &= G_1 + G_2z^{-dF_s} \\
H(e^{j\omega}) &= G_1 + G_2e^{-j\omega dF_s} \\
\end{split}
\end{equation} 
Given $\omega_c=2 \pi (c+q) R_s/F_s$ the freq domain samples of the channel model are:
\begin{equation}
\begin{split}
H(e^{j\omega_c}) &= G_1 + G_2e^{-j\omega_c d F_s} \\
H(e^{j\omega_c}) &= G_1 + G_2e^{-2 \pi j (c+q) d R_s}
\end{split}
\end{equation}
where $c=0,...N_c-1$ is the carrier index and $q$ is a constant that defines the frequency of the first carrier.

\section{Fine Timing Requirements}

\begin{figure} [h]
\caption{Fine timing model.
At top is the tx signal $x(n)$, the received signal is the sum of $y_1(n)$ and $y_2(n)$.
Shaded regions are ISI from past and future symbols.
We wish to select $s$ such that we extract $M$ samples free of ISI.}
\vspace{5mm}
\label{fig:fine_timing}
\begin{center}
\begin{tikzpicture}[>=triangle 45,x=1.0cm,y=1.0cm]

\draw [<->] (1,6.5) -- (2,6.5); \draw [<->] (2,6.5) -- (5,6.5);
\node[align=center] at (1.5,6.75) {$N_{cp}$};
\node[align=center] at (3.5,6.75) {$M$};
\draw [very thin,gray] (1,6.25) -- (1,6.75);
\draw [very thin,gray] (5,6.25) -- (5,6.75);
\draw [very thin,gray] (2,6.25) -- (2,6.75);

\draw (1,7) rectangle (5,8);
\draw (2,7) -- (2,8);
\node[align=left] at (0.5,7.5) {$x(n)$};
\draw [very thin,gray,->] (2,8.5) -- (2,8);
\node[align=center] at (2,8.75) {$n=0$};

\draw (1,5) rectangle (5,6);
\draw (2,5) -- (2,6);
\node[align=left] at (-0.25,5.5) {$y_1(n)=x(n)$};

\draw (1.5,3.5) rectangle (5.5,4.5);
\draw (2.5,3.5) -- (2.5,4.5);
\node[align=left] at (-0.75,4) {$y_2(n)=x(n-N_{ds})$};

\draw [<->] (1,3) -- (1.5,3);
\draw [very thin,gray] (1,2.75) -- (1,3.25);
\draw [very thin,gray] (1.5,2.75) -- (1.5,3.25);
\node[align=center] at (1.25,2.5) {$N_{ds}$};

\fill[fill=gray] (5,5) rectangle (5.5,6);
\fill[fill=gray] (1,3.5) rectangle (1.5,4.5);

\draw [very thin,gray,->] (1.75,2) -- (1.75,3.5);
\node[align=center] at (1.75,1.75) {$n=s$};

\end{tikzpicture}
\end{center}
\end{figure}
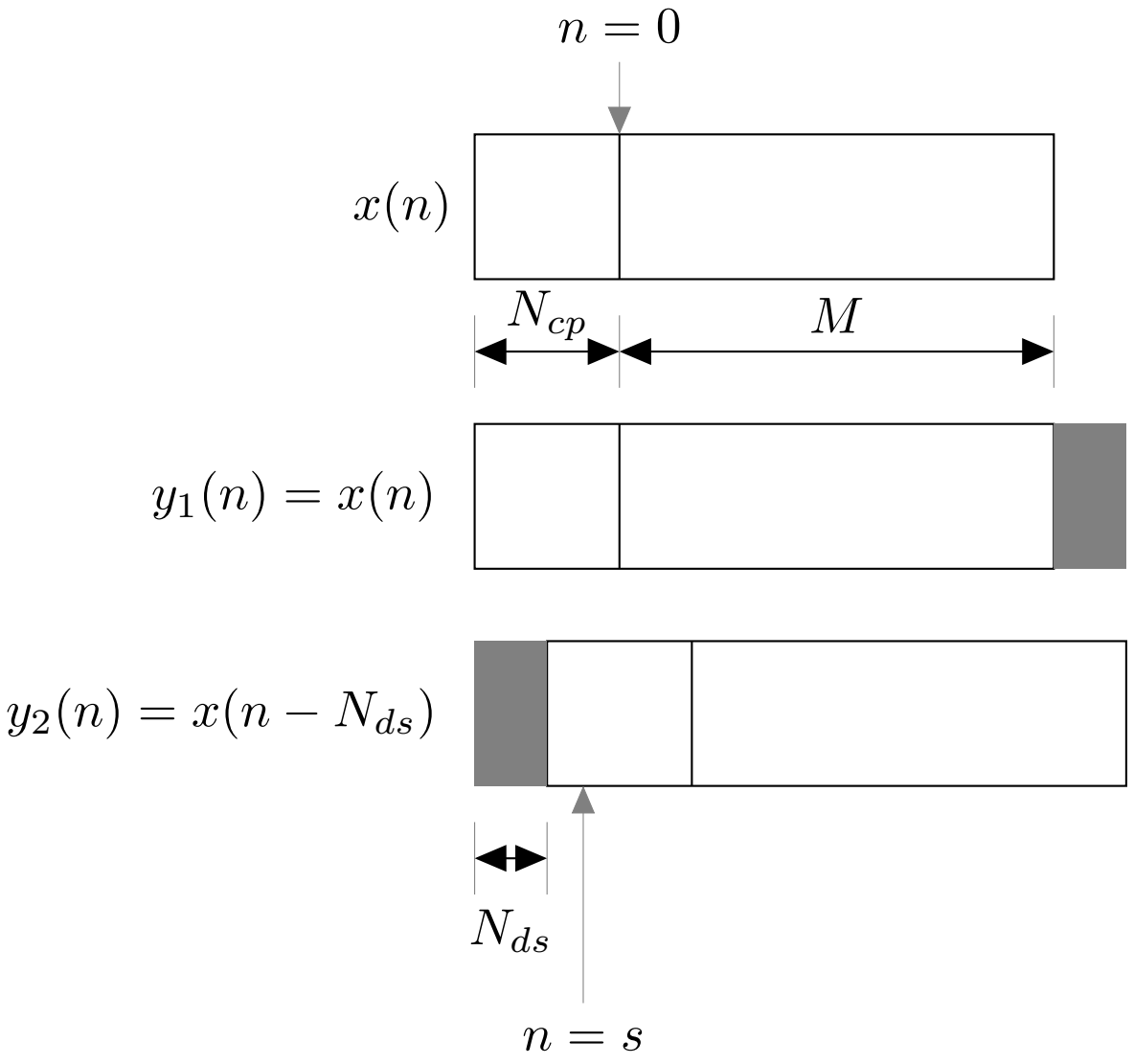

Consider an OFDM symbol $x(n)$ from the transmitter around $n=0$ (Figure \ref{fig:fine_timing}).
This consists of a cyclic prefix in samples $n=-N_{cp}...-1$, followed by M samples $n=0,..,M-1$.
Adjacent symbols start at $n=q(N_{cp}+M)$ where $q$ is an integer.

Consider the signal passing through a multipath channel with delay spread of $d$ seconds or $N_{ds}=dF_s$ samples.
The received signal is the sum of several signals with delays in the interval $[0,N_{ds}]$ samples.
For the purpose of modelling timing in OFDM systems, this can be expressed as the sum of two components with delays at either end of the interval $[0,N_{ds}]$:
\begin{equation}
\begin{split}
y(n) &= G_1x(n) + G_2x(n-N_{ds}) \\
     &= y_1(n) + y_2(n-N_{ds}) \\
\end{split}
\end{equation}
Given the received time domain signal $y(n)$, we need to choose $s$ such that we can extract $M$ ISI-free samples $y(n+s), n=0,...,M-1$ that define the current OFDM symbol.

Consider $y_1(n)$ in Figure \ref{fig:fine_timing}.
To avoid ISI from the next symbol, we need $M$ ISI-free samples when the delay is 0, which defines an upper limit of $s=0$.
Now consider $y_2(n)$; to avoid ISI from the previous symbol, we need to sample the received symbol just after the longest delay component of the previous symbol has decayed, or $s>-N_{cp}+N_{ds}$.
A reasonable choice for $s$ such that we have no ISI from past or future symbols is therefore:
\begin{equation}
\label{eq:ideal_sampling}
-N_{cp}+N_{ds} < s \le 0
\end{equation}
A point half way along this interval would maximise robustness in the presence of fine timing estimator errors.
The choice of $s$ will dictate which subset of $M$ samples we extract from the $N_{cp}+M$ length symbol, which will apply a time shift of $s$ samples relative to the $n=0$ sampling instant.
In the frequency domain, this time shift can be modelled as a freq dependent phase shift.

\makeatletter\let\section\@IEEEappendixsavesection\makeatother
\bibliographystyle{IEEEbib}
\bibliography{2026_rade_v2_refs}

\end{document}

%% file: 260203_inf_loss_SNR3k_models.tex
\setlength{\unitlength}{1pt}
\begin{picture}(0,0)
\includegraphics[scale=1]{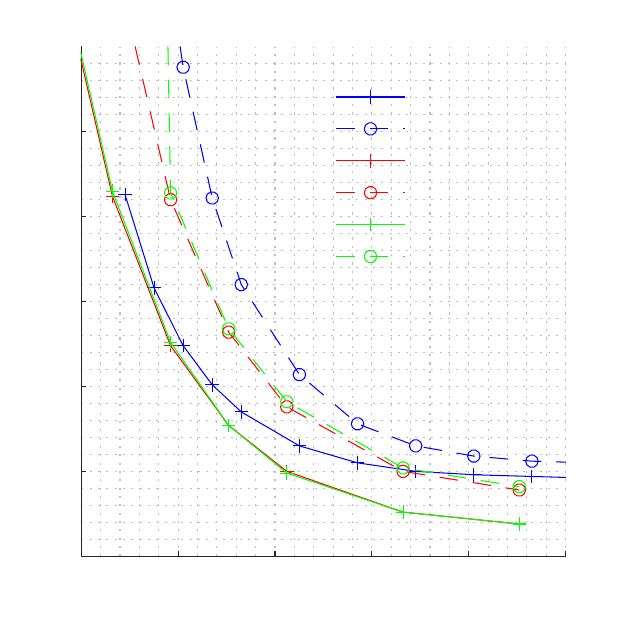}
\end{picture}%
\begin{picture}(300,300)(0,0)
\fontsize{9}{0}\selectfont\put(39,28.228){\makebox(0,0)[t]{\textcolor[rgb]{0.15,0.15,0.15}{{-5}}}}
\fontsize{9}{0}\selectfont\put(85.5,28.228){\makebox(0,0)[t]{\textcolor[rgb]{0.15,0.15,0.15}{{0}}}}
\fontsize{9}{0}\selectfont\put(132,28.228){\makebox(0,0)[t]{\textcolor[rgb]{0.15,0.15,0.15}{{5}}}}
\fontsize{9}{0}\selectfont\put(178.5,28.228){\makebox(0,0)[t]{\textcolor[rgb]{0.15,0.15,0.15}{{10}}}}
\fontsize{9}{0}\selectfont\put(225,28.228){\makebox(0,0)[t]{\textcolor[rgb]{0.15,0.15,0.15}{{15}}}}
\fontsize{9}{0}\selectfont\put(271.5,28.228){\makebox(0,0)[t]{\textcolor[rgb]{0.15,0.15,0.15}{{20}}}}
\fontsize{9}{0}\selectfont\put(35.832,33){\makebox(0,0)[r]{\textcolor[rgb]{0.15,0.15,0.15}{{0.05}}}}
\fontsize{9}{0}\selectfont\put(35.832,73.75){\makebox(0,0)[r]{\textcolor[rgb]{0.15,0.15,0.15}{{0.1}}}}
\fontsize{9}{0}\selectfont\put(35.832,114.5){\makebox(0,0)[r]{\textcolor[rgb]{0.15,0.15,0.15}{{0.15}}}}
\fontsize{9}{0}\selectfont\put(35.832,155.25){\makebox(0,0)[r]{\textcolor[rgb]{0.15,0.15,0.15}{{0.2}}}}
\fontsize{9}{0}\selectfont\put(35.832,196){\makebox(0,0)[r]{\textcolor[rgb]{0.15,0.15,0.15}{{0.25}}}}
\fontsize{9}{0}\selectfont\put(35.832,236.75){\makebox(0,0)[r]{\textcolor[rgb]{0.15,0.15,0.15}{{0.3}}}}
\fontsize{9}{0}\selectfont\put(155.25,17.228){\makebox(0,0)[t]{\textcolor[rgb]{0.15,0.15,0.15}{{SNR3k (dB)}}}}
\fontsize{9}{0}\selectfont\put(16.832,155.25){\rotatebox{90}{\makebox(0,0)[b]{\textcolor[rgb]{0.15,0.15,0.15}{{loss}}}}}
\fontsize{8}{0}\selectfont\put(200.814,253.439){\makebox(0,0)[l]{\textcolor[rgb]{0,0,0}{{V1 AWGN}}}}
\fontsize{8}{0}\selectfont\put(200.814,238.127){\makebox(0,0)[l]{\textcolor[rgb]{0,0,0}{{V1 MPP}}}}
\fontsize{8}{0}\selectfont\put(200.814,222.815){\makebox(0,0)[l]{\textcolor[rgb]{0,0,0}{{V2 AWGN Genie}}}}
\fontsize{8}{0}\selectfont\put(200.814,207.503){\makebox(0,0)[l]{\textcolor[rgb]{0,0,0}{{V2 MPP Genie}}}}
\fontsize{8}{0}\selectfont\put(200.814,192.191){\makebox(0,0)[l]{\textcolor[rgb]{0,0,0}{{V2 AWGN rx2}}}}
\fontsize{8}{0}\selectfont\put(200.814,176.879){\makebox(0,0)[l]{\textcolor[rgb]{0,0,0}{{V2 MPP rx2}}}}
\end{picture}

%% file: 260203_inf_loss_PNR3k_models.tex
\setlength{\unitlength}{1pt}
\begin{picture}(0,0)
\includegraphics[scale=1]{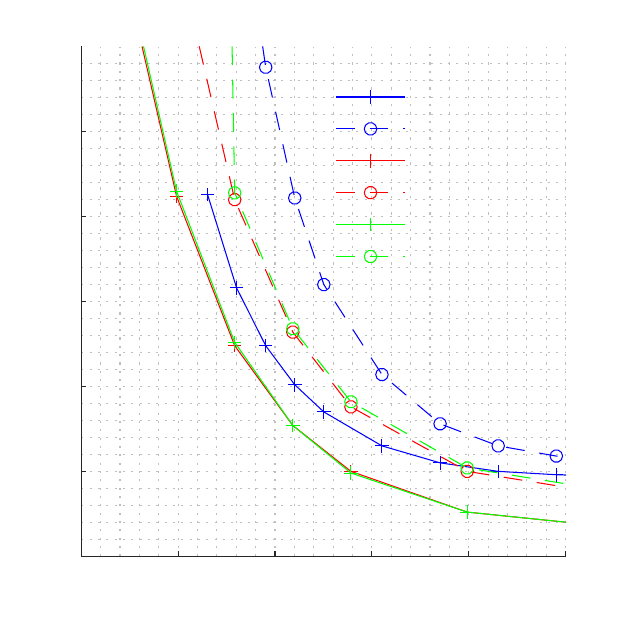}
\end{picture}%
\begin{picture}(300,300)(0,0)
\fontsize{9}{0}\selectfont\put(39,28.228){\makebox(0,0)[t]{\textcolor[rgb]{0.15,0.15,0.15}{{-5}}}}
\fontsize{9}{0}\selectfont\put(85.5,28.228){\makebox(0,0)[t]{\textcolor[rgb]{0.15,0.15,0.15}{{0}}}}
\fontsize{9}{0}\selectfont\put(132,28.228){\makebox(0,0)[t]{\textcolor[rgb]{0.15,0.15,0.15}{{5}}}}
\fontsize{9}{0}\selectfont\put(178.5,28.228){\makebox(0,0)[t]{\textcolor[rgb]{0.15,0.15,0.15}{{10}}}}
\fontsize{9}{0}\selectfont\put(225,28.228){\makebox(0,0)[t]{\textcolor[rgb]{0.15,0.15,0.15}{{15}}}}
\fontsize{9}{0}\selectfont\put(271.5,28.228){\makebox(0,0)[t]{\textcolor[rgb]{0.15,0.15,0.15}{{20}}}}
\fontsize{9}{0}\selectfont\put(35.832,33){\makebox(0,0)[r]{\textcolor[rgb]{0.15,0.15,0.15}{{0.05}}}}
\fontsize{9}{0}\selectfont\put(35.832,73.75){\makebox(0,0)[r]{\textcolor[rgb]{0.15,0.15,0.15}{{0.1}}}}
\fontsize{9}{0}\selectfont\put(35.832,114.5){\makebox(0,0)[r]{\textcolor[rgb]{0.15,0.15,0.15}{{0.15}}}}
\fontsize{9}{0}\selectfont\put(35.832,155.25){\makebox(0,0)[r]{\textcolor[rgb]{0.15,0.15,0.15}{{0.2}}}}
\fontsize{9}{0}\selectfont\put(35.832,196){\makebox(0,0)[r]{\textcolor[rgb]{0.15,0.15,0.15}{{0.25}}}}
\fontsize{9}{0}\selectfont\put(35.832,236.75){\makebox(0,0)[r]{\textcolor[rgb]{0.15,0.15,0.15}{{0.3}}}}
\fontsize{9}{0}\selectfont\put(155.25,17.228){\makebox(0,0)[t]{\textcolor[rgb]{0.15,0.15,0.15}{{PNR3k (dB)}}}}
\fontsize{9}{0}\selectfont\put(16.832,155.25){\rotatebox{90}{\makebox(0,0)[b]{\textcolor[rgb]{0.15,0.15,0.15}{{loss}}}}}
\fontsize{8}{0}\selectfont\put(200.814,253.439){\makebox(0,0)[l]{\textcolor[rgb]{0,0,0}{{V1 AWGN}}}}
\fontsize{8}{0}\selectfont\put(200.814,238.127){\makebox(0,0)[l]{\textcolor[rgb]{0,0,0}{{V1 MPP}}}}
\fontsize{8}{0}\selectfont\put(200.814,222.815){\makebox(0,0)[l]{\textcolor[rgb]{0,0,0}{{V2 AWGN Genie}}}}
\fontsize{8}{0}\selectfont\put(200.814,207.503){\makebox(0,0)[l]{\textcolor[rgb]{0,0,0}{{V2 MPP Genie}}}}
\fontsize{8}{0}\selectfont\put(200.814,192.191){\makebox(0,0)[l]{\textcolor[rgb]{0,0,0}{{V2 AWGN rx2}}}}
\fontsize{8}{0}\selectfont\put(200.814,176.879){\makebox(0,0)[l]{\textcolor[rgb]{0,0,0}{{V2 MPP rx2}}}}
\end{picture}

%% file: 260704_wer.tex
\setlength{\unitlength}{1pt}
\begin{picture}(0,0)
\includegraphics[scale=1]{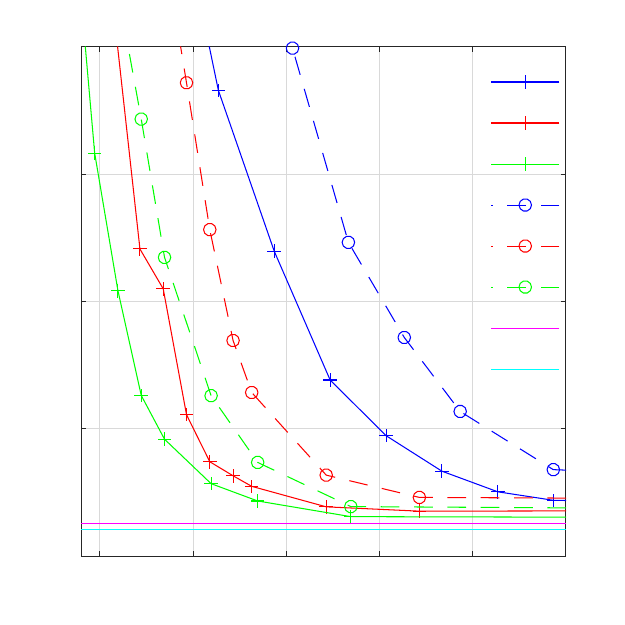}
\end{picture}%
\begin{picture}(300,300)(0,0)
\fontsize{9}{0}\selectfont\put(47.9424,25.8418){\makebox(0,0)[t]{\textcolor[rgb]{0.15,0.15,0.15}{{-5}}}}
\fontsize{9}{0}\selectfont\put(92.6538,25.8418){\makebox(0,0)[t]{\textcolor[rgb]{0.15,0.15,0.15}{{0}}}}
\fontsize{9}{0}\selectfont\put(137.365,25.8418){\makebox(0,0)[t]{\textcolor[rgb]{0.15,0.15,0.15}{{5}}}}
\fontsize{9}{0}\selectfont\put(182.077,25.8418){\makebox(0,0)[t]{\textcolor[rgb]{0.15,0.15,0.15}{{10}}}}
\fontsize{9}{0}\selectfont\put(226.789,25.8418){\makebox(0,0)[t]{\textcolor[rgb]{0.15,0.15,0.15}{{15}}}}
\fontsize{9}{0}\selectfont\put(271.5,25.8418){\makebox(0,0)[t]{\textcolor[rgb]{0.15,0.15,0.15}{{20}}}}
\fontsize{9}{0}\selectfont\put(34.248,33){\makebox(0,0)[r]{\textcolor[rgb]{0.15,0.15,0.15}{{0}}}}
\fontsize{9}{0}\selectfont\put(34.248,94.125){\makebox(0,0)[r]{\textcolor[rgb]{0.15,0.15,0.15}{{10}}}}
\fontsize{9}{0}\selectfont\put(34.248,155.25){\makebox(0,0)[r]{\textcolor[rgb]{0.15,0.15,0.15}{{20}}}}
\fontsize{9}{0}\selectfont\put(34.248,216.375){\makebox(0,0)[r]{\textcolor[rgb]{0.15,0.15,0.15}{{30}}}}
\fontsize{9}{0}\selectfont\put(34.248,277.5){\makebox(0,0)[r]{\textcolor[rgb]{0.15,0.15,0.15}{{40}}}}
\fontsize{10}{0}\selectfont\put(155.25,12.8418){\makebox(0,0)[t]{\textcolor[rgb]{0.15,0.15,0.15}{{SNR3k (dB)}}}}
\fontsize{10}{0}\selectfont\put(19.248,155.25){\rotatebox{90}{\makebox(0,0)[b]{\textcolor[rgb]{0.15,0.15,0.15}{{WER (\%)}}}}}
\fontsize{8}{0}\selectfont\put(229.158,260.643){\makebox(0,0)[r]{\textcolor[rgb]{0,0,0}{{SSB AWGN}}}}
\fontsize{8}{0}\selectfont\put(229.158,240.956){\makebox(0,0)[r]{\textcolor[rgb]{0,0,0}{{RADE V1 AWGN}}}}
\fontsize{8}{0}\selectfont\put(229.158,221.269){\makebox(0,0)[r]{\textcolor[rgb]{0,0,0}{{RADE V2 AWGN}}}}
\fontsize{8}{0}\selectfont\put(229.158,201.582){\makebox(0,0)[r]{\textcolor[rgb]{0,0,0}{{SSB MPP}}}}
\fontsize{8}{0}\selectfont\put(229.158,181.895){\makebox(0,0)[r]{\textcolor[rgb]{0,0,0}{{RADE V1 MPP}}}}
\fontsize{8}{0}\selectfont\put(229.158,162.208){\makebox(0,0)[r]{\textcolor[rgb]{0,0,0}{{RADE V2 MPP}}}}
\fontsize{8}{0}\selectfont\put(229.158,142.521){\makebox(0,0)[r]{\textcolor[rgb]{0,0,0}{{FARGAN}}}}
\fontsize{8}{0}\selectfont\put(229.158,122.834){\makebox(0,0)[r]{\textcolor[rgb]{0,0,0}{{clean}}}}
\end{picture}

%% file: wer_table.tex
\begin{table}
  \centering
  \caption{\textnormal{SNR3k} (\textnormal{dB}) at 10\% and 30\% WER, and gain relative to SSB.}
  \label{tab:wer}
  \begin{tabular}{lrrrr}
    \toprule
    & \multicolumn{2}{c}{SNR3k (dB)} & \multicolumn{2}{c}{Gain vs SSB (dB)} \\
    \cmidrule(lr){2-3}\cmidrule(lr){4-5}
    & 10\% WER & 30\% WER & 10\% WER & 30\% WER \\
    \midrule
    \multicolumn{5}{l}{\textit{AWGN}} \\
    \quad SSB  & 10.0 &  2.9 & \textcolor{gray}{---}  & \textcolor{gray}{---}  \\
    \quad V1   &  0.0 & $-3.3$ & 10.0 & 6.2 \\
    \quad V2   & $-1.8$ & $-5.1$ & \textbf{11.8} & \textbf{8.0} \\
    \midrule
    \multicolumn{5}{l}{\textit{MPP}} \\
    \quad SSB  & 15.8 &  7.3 & \textcolor{gray}{---}  & \textcolor{gray}{---}  \\
    \quad V1   &  4.9 &  0.4 & 10.9 & 6.9 \\
    \quad V2   &  2.2 & $-2.3$ & \textbf{13.6} & \textbf{9.6} \\
    \bottomrule
  \end{tabular}
\end{table}

%% file: ota_table.tex
\begin{table}
  \centering
  \caption{Subjective ranking results ($n=58$, 1=best, 3=worst).}
  \label{tab:ota_table}
  \begin{tabular}{lrrrr}
    \toprule
    & \shortstack{Mean\\rank} & \shortstack{Std\\~} & \multicolumn{2}{c}{vs SSB} \\
    \cmidrule(lr){4-5}
    &  & & Win / Loss / Tie & $p$ \\
    \midrule
    SSB  & 3.00 & 0.00 & \textcolor{gray}{---} & \textcolor{gray}{---} \\
    V1   & 1.48 & 0.50 & 58 / 0 / 0  & $<0.001$ \\
    V2   & 1.33 & 0.47 & 58 / 0 / 0  & $<0.001$ \\
    \midrule
    \multicolumn{3}{l}{V2 vs V1} & 28 / 19 / 11 & 0.12 \\
    \bottomrule
  \end{tabular}
\end{table}